\documentclass[a4paper,fleqn]{cas-dc}

\usepackage[numbers]{natbib}

\usepackage{type1cm}
\usepackage{subcaption}
\usepackage{float}
\usepackage{bbm}
\usepackage{afterpage}
\usepackage{placeins}

\def\tsc#1{\csdef{#1}{\textsc{\lowercase{#1}}\xspace}}
\tsc{WGM}
\tsc{QE}
\tsc{EP}
\tsc{PMS}
\tsc{BEC}
\tsc{DE}

\begin{document}

\let\WriteBookmarks\relax
\def\floatpagepagefraction{1}
\def\textpagefraction{.001}
\shorttitle{Scheduler-Aware Evaluation of Job Duration Prediction}
\shortauthors{D. Leone et~al.}

\title [mode = title]{Scheduler-Aware Evaluation of Job Duration Prediction in HPC Scheduling}                      

\author[1]{Davide Leone}[type=editor,
                        auid=000,bioid=1,
                        orcid=0009-0000-7697-8863]
\cormark[1]
\ead{davide.leone6@unibo.it}

\credit{Conceptualization, Data curation, Formal analysis, Investigation, Methodology, Software, Validation, Visualization, Writing - Original draft, Writing - Review \& Editing}

\author[2]{Andrea Borghesi}[
                        orcid=0000-0002-2298-2944]
\cormark[2]
\ead{andrea.borghesi3@unibo.it}
\credit{Conceptualization, Formal analysis, Methodology, Supervision, Validation, Writing - Review \& Editing}

\author[2]{Zeynep Kiziltan}[
                        orcid=0000-0003-0412-4396]
\cormark[2]
\ead{zeynep.kiziltan@unibo.it}
\credit{Conceptualization, Formal analysis, Methodology, Validation, Writing - Review \& Editing}

\author[1]{Francesco Antici}[
                        orcid=0000-0002-1125-0588]
\cormark[2]
\ead{francesco.antici@unibo.it}
\credit{Data curation, Formal analysis, Methodology, Visualization, Writing - Review \& Editing}

\author[1]{Andrea Acquaviva}[
                        orcid=0000-0002-7323-759X]
\cormark[2]
\ead{andrea.acquaviva@unibo.it}
\credit{Supervision, Project administration}

\affiliation[1]{organization={DEI, University of Bologna},
                addressline={Viale Risorgimento 2}, 
                city={Bologna},
                postcode={40136},
                country={Italy}}

\affiliation[2]{organization={DISI, University of Bologna},
                addressline={Viale Risorgimento 2}, 
                city={Bologna},
                postcode={40136},
                country={Italy}}

\cortext[cor1]{Corresponding author}
\cortext[cor2]{Principal corresponding author}

\begin{abstract}
    Job duration prediction plays a central role in High-Performance Computing (HPC) job scheduling, as many scheduling policies rely on user-provided duration estimates that are often inaccurate. Although recent advances in machine learning have substantially improved duration prediction accuracy, whether these improvements translate into better scheduling performance remains unclear.
    In this work, we present a systematic study of the relationship between prediction accuracy and scheduling performance. We integrate multiple prediction methods into commonly used scheduling policies and evaluate them using workloads derived from two production HPC systems under varying load conditions. 
    Our results show that improvements in prediction accuracy do not necessarily yield proportional gains in scheduling quality, and that the impact of prediction quality depends strongly on both system load and scheduling policy. Moreover, under high-load conditions, scheduling performance is driven primarily by local errors in the duration-based ordering of competing jobs, which can trigger cascading effects that increase both average waiting time and average slowdown. 
    Motivated by these results, we introduce two scheduling-aware metrics that quantify the impact of prediction-induced job queue reordering, explicitly accounting for queue composition, resource contention, and job characteristics. Experimental results show that these metrics are substantially more predictive of scheduling behavior than traditional prediction metrics.
    Overall, our findings reveal a fundamental gap between prediction-level accuracy and system-level effectiveness, highlighting the need for scheduler-aware evaluation methodologies that capture the consequences of prediction errors and provide a more meaningful assessment of prediction quality in HPC scheduling environments.
\end{abstract}




\maketitle

\section{Introduction}

High-Performance Computing (HPC) systems provide the computational infrastructure for large-scale scientific simulations, engineering analyses, and data-intensive applications. In these environments, users submit computational tasks (\textit{jobs}) for execution, using shared resources such as CPUs, GPUs, and memory. An HPC job consists of an application, its input data and execution requirements. A sequence of jobs submitted over time is referred to as \textit{workload}. Since resources are limited, submitted jobs are often placed in a waiting \textit{queue} until sufficient resources become available. 
Coordinating this contention among users is the responsibility of the \textit{workload management system}, that decides which job should run next. This process, referred to as \textit{scheduling}, directly determines system efficiency and user experience. Scheduling performance is commonly evaluated through metrics such as \textit{average waiting time}, which measures how long jobs remain in the queue before execution, and \textit{average slowdown}, which quantifies job delay relative to execution time. Reducing these metrics benefits users through faster turnaround times and system administrators through improved resource utilization and productivity.

Many scheduling policies used in HPC systems~\cite{kyaw2020review} rely on job duration estimates to guide scheduling decisions. For instance, \textit{shortest job first} prioritizes queued jobs with shorter expected durations. 
In practice, these estimates are typically provided by users at job submission but are often highly inaccurate~\cite{baileylee2005users}, leading to inefficient resource allocation, increased waiting times, and degraded scheduling performance~\cite{chiang2002impact}.
To address this limitation, Machine Learning (ML) techniques have been employed for job duration prediction. Recent studies report substantial improvements over user-provided estimates, using approaches ranging from classical regression models to advanced neural architectures and retrieval-augmented large language models~\cite{park2017runtime, wang2019novel, chen2020runtime, pumma2017runtime, lehai2025hdem, romerougalde2026evaluating, chen2023pc, yildirim2026predicting, liu2025ora}. These advances suggest that more accurate predictions should enable better scheduling decisions and improve system-level performance.

However, the relationship between prediction accuracy and scheduling performance remains underexplored. While job duration prediction has been extensively studied as a standalone ML problem~\cite{menear2023mastering}, considerably less attention has been devoted to how prediction errors affect scheduling outcomes once predictors are deployed within a scheduler. 
Prediction quality is typically evaluated using global workload-wide error metrics, such as \textit{mean absolute error}, \textit{root mean squared error}, and \textit{mean absolute percentage error}. However, aggregate accuracy does not necessarily translate into better scheduling performance, as scheduling decisions depend on complex interactions among workload characteristics, resource availability, job competition, and scheduling policies~\cite{chiang2002impact,tsafrir2007backfilling,savin2021influence}. This hypothesis raises a broader question: can prediction quality be characterized in a way that better reflects its impact on scheduling decisions? More specifically, can scheduler-aware metrics quantify how job duration prediction errors distort queue evolution and ultimately affect scheduling performance? 

In this paper, we investigate this question through the following contributions:
\begin{itemize}
    \item We present a systematic experimental methodology to study the relationship between job duration prediction accuracy and scheduling performance in HPC systems. 
    This enables controlled comparisons across prediction approaches, scheduling policies, workload traces, and operating conditions using real production workloads and a simulation-based framework.
    \item Through an extensive empirical evaluation, we show that improvements in traditional prediction metrics (e.g., MAE) do not necessarily yield proportional gains in scheduling performance. The relationship between prediction quality and scheduling effectiveness depends strongly on scheduler behavior, workload characteristics, and system load. 
    \item We investigate how different prediction error patterns, including overestimation and underestimation, affect scheduling outcomes under varying levels of resource contention. Our results reveal that local queue ordering errors among competing jobs are the primary mechanism through which prediction errors affect scheduling decisions, making scheduling performance more sensitive to queue-level reordering than to global prediction accuracy.
    \item Building on these observations, we propose two sched-uler-aware \textit{ordering damage} metrics that quantify the structural impact of prediction-induced queue reordering. Unlike traditional prediction metrics, they capture the mechanisms through which prediction errors affect queue evolution and ultimately influence waiting time and slowdown, providing a more faithful characterization of scheduling degradation. 
    \item Lastly, we derive practical implications for the design and evaluation of predictive scheduling systems. Our findings highlight the need for scheduler-aware evaluation methodologies and motivate future decision-focused learning approaches that optimize prediction models directly with respect to scheduling objectives rather than prediction accuracy alone.
\end{itemize}

In the rest of the paper, we first introduce, in Section~\ref{sec:back_and_rel}, background concepts used throughout the paper and review prior work. 
Then in Sections~\ref{sec:meth} and~\ref{sec:results}, we present our experimental evaluation methodology and the obtained results, while in Sections~\ref{sec:results_3} and~\ref{sec:results_4} we propose and evaluate the scheduler-aware metrics. 
Finally, we conclude in Section~\ref{sec:conc}.

\section{Background and Related Work}\label{sec:back_and_rel}

This section introduces the background necessary to understand job duration prediction in HPC scheduling and reviews related work to identify the research gap addressed by this study.

\subsection{HPC Systems}

HPC systems are large-scale computing infrastructures designed to execute computationally intensive applications in scientific, engineering, and industrial domains. 
They typically consist of thousands of interconnected compute nodes providing processing, memory, and accelerator resources such as GPUs. Users submit computational \textit{jobs} specifying resource requirements (e.g., nodes, CPUs, and GPUs, and memory), together with an upper bound on execution time, commonly referred to as the \emph{wall-time} limit \cite{kyaw2020review}. The sequence of jobs submitted over time is referred to as the \emph{workload}, commonly represented as traces containing job submission times, resource requests, duration information, and other metadata. 
As production systems serve multiple users and applications, workloads exhibit substantial variability in job arrival patterns and resource requirements. 

\paragraph{\textbf{Job Scheduling.}}

Submitted jobs are managed by a \emph{workload management system}, with popular production systems including Slurm \cite{yoo2003slurm}, PBSPro \cite{nitzberg2004pbspro}, and  Flux \cite{ahn2014flux}.  
These systems perform \emph{job dispatching}, comprising two complementary tasks: \emph{job scheduling}, which determines the order in which queued jobs are considered for execution, and \emph{resource allocation}, which assigns resources to the selected jobs. In this work, we focus on the scheduling component.

Scheduling policies prioritize queued jobs as resources become available. Common examples include First-Come First-Served (FCFS), which preserves submission order; Shortest Job First (SJF), which prioritizes jobs with shorter expected durations; and backfilling policies, such as EASY Backfilling, which allow selected jobs to bypass others to improve resource utilization~\cite{tsafrir2007backfilling}.
Since many scheduling decisions depend directly or indirectly on expected job duration, its estimation plays a central role in scheduling effectiveness.

\paragraph{\textbf{Job Duration Prediction and Scheduling Performance.}}

Users are required to provide job duration estimates at submission, which serve as the wall-time limit and inform scheduling decisions, including resource reservations, job prioritization, and backfilling opportunities. However, user estimates are often highly inaccurate and tend to overestimate actual duration \cite{baileylee2005users}, motivating extensive research on ML-based prediction.

Scheduling performance is commonly evaluated through metrics that capture both system efficiency and user experience. 
We focus on Average Waiting Time (AWT), which measures time spent in the queue before execution, and Average Slowdown (ASD), which normalizes delay by job duration \cite{chiang2002impact,savin2021influence}. These metrics are widely adopted to directly quantify the impact of scheduling decisions on workload responsiveness.

\paragraph{\textbf{Simulation-Based Evaluation.}}

Evaluating scheduling algorithms on production HPC systems is challenging, as experiments may interfere with users, require administrative privileges, and are difficult to reproduce under controlled conditions. Moreover, comparing policies under identical workloads and system conditions is also impractical on live systems.
Therefore, scheduling research commonly relies on simulations driven by historical workload traces, enabling controlled and reproducible comparisons of scheduling policies, prediction methods, and workload characteristics without disrupting production operations.

\subsection{Related Work}

Prediction-assisted resource management has been widely explored across scientific workflows and heterogeneous computing environments to guide task scheduling, node selection, and workload co-location~\cite{bader2024lotaru,lawenda2025prediction,shin2026prediction}. These studies highlight that the practical value of predictions lies not only in their statistical accuracy, but also in how effectively they support downstream operational decisions and advance system-level objectives, such as reducing energy consumption and costs or improving service-level agreement compliance.

In HPC systems, this perspective motivates the investigation of how job duration estimates influence scheduling behavior. Existing research in this domain spans two complementary directions: studies focused primarily on improving the predictive accuracy of ML-based job duration models~\cite{park2017runtime,wang2019novel,chen2020runtime, pumma2017runtime,lehai2025hdem,romerougalde2026evaluating,chen2023pc,yildirim2026predicting,liu2025ora, menear2023mastering}, and studies exploring how these estimates can be integrated into HPC scheduling policies~\cite{chiang2002impact,tsafrir2007backfilling,savin2021influence,galleguillos2017data,gaussier2015improving,naghshnejad2018adaptive,tanash2019improving,loreti2025duration,cunha2023smdp}. The remainder of this section reviews these two research directions, with particular emphasis on the relationship between prediction quality and scheduling performance.

\paragraph{\textbf{ML-Based Job Duration Prediction Methods.}}

A large body of research has applied ML to job duration prediction.
Early approaches rely on statistical and regression models trained on workload traces. 
Park et al.~\cite{park2017runtime} propose a three-phase method that extracts relevant features, clusters jobs, and predicts duration based on within-cluster similarity. Wang et al.~\cite{wang2019novel} introduce a two-step prediction approach that combines additional job characteristics with a fusion mechanism, while Chen et al.~\cite{chen2020runtime} evaluate ensemble methods and demonstrate the strong performance of gradient-boosting models, particularly LightGBM, across HPC workloads.
Additionally, Pumma et al.~\cite{pumma2017runtime} propose an application profile-driven estimation framework for CERN's two-tier offline ALICE cluster.

More recent studies explore advanced learning architectures. Le Hai et al.~\cite{lehai2025hdem} propose HDEM, a hierarchical dynamic ensemble architecture that combines multiple predictors and dynamically adjusts their contributions based on workload variations. 
Romero-Ugalde et al~\cite{romerougalde2026evaluating} instead investigate the use of ensemble neural network predictions to support conservative wall-time recommendations.
Chen et al.~\cite{chen2023pc} propose a transformer-based model leveraging clustered job categories and duration-aware feature selection, 
while Yildirim et al.~\cite{yildirim2026predicting} investigate neural models for predicting duration and resource utilization across integrated cloud and HPC systems.
Recent research explores the use of large language models (LLMs) for job duration prediction -- e.g., Liu et al.~\cite{liu2025ora} introduce ORA, a retrieval-augmented language model that combines job metadata with script-level information and retrieves similar historical jobs to guide the prediction.

Across the literature, prediction performance is commonly evaluated using metrics such as Mean Absolute Error (MAE), Mean Absolute Percentage Error (MAPE), Mean Squared Error (MSE), or Root Mean Squared Error (RMSE), as also discussed by Menear et al.~\cite{menear2023mastering}.
These traditional error metrics aggregate errors globally across a workload, potentially obscuring local error patterns and their impact on relative job ordering within individual queues.

\paragraph{\textbf{Integration of Job Duration Prediction Methods into Scheduling Policies.}}

Several studies have investigated how job duration information can improve scheduling decisions. 
Chiang et al.~\cite{chiang2002impact} show that more accurate duration information can significantly reduce waiting times and improve resource utilization. Similarly, Tsafrir et al.~\cite{tsafrir2007backfilling} and Galleguillos et al.~\cite{galleguillos2017data} demonstrate the benefits of replacing user-provided estimates with history-based predictions, while Savin et al.~\cite{savin2021influence} show that perfect duration knowledge can reduce queue lengths and average slowdown.
However, these studies generally rely on heuristic or idealized prediction mechanisms, offering limited insight into the scheduling effects of errors produced by modern ML predictors. 

More recent work has sought to bridge this gap by integrating ML-based duration predictors directly into scheduling policies. Gaussier et al.~\cite{gaussier2015improving} integrate a duration predictor into a backfilling scheduler and report improvements using real workload traces. Naghshnejad and Singhal~\cite{naghshnejad2018adaptive} similarly incorporate adaptive duration prediction into the Alea2 scheduling simulator,  reporting performance gains across multiple HPC datasets. Tanash et al.~\cite{tanash2019improving} integrate a supervised learning model directly into a Slurm simulator, reporting a dramatic reduction in turnaround time for large-scale jobs, while Loreti et al.~\cite{loreti2025duration} validate similar benefits on modern Tier-0 supercomputer traces, showing that even relatively simple prediction modules can consistently improve scheduling performance. 

Cunha et al.~\cite{cunha2023smdp} provide a complementary perspective by formulating HPC batch scheduling as a Semi-Markov Decision Process and developing an online deep reinforcement learning scheduler. They explicitly examine the effects of the noise in duration estimation across cluster sizes and workload types, including real supercomputing traces.

\paragraph{\textbf{Limitations of the State of the Art.}}

While valuable, state-of-the-art studies provide only a partial understanding of the relationship between prediction quality and scheduling performance. Existing evaluations are often tied to specific predictors, scheduling policies, or experimental configurations, leaving unclear whether improved prediction accuracy consistently translates into scheduling gains across policies, workloads, and operating conditions.

\begin{table}[htbp]
    \centering
    \fontsize{6}{7}\selectfont
    \setlength{\tabcolsep}{2 pt}
    \begin{tabular}{|l|c|c|c|c|}
        \hline
        \textbf{Related Work} & \makecell{\textbf{ML-based}\\\textbf{Prediction}} & \makecell{\textbf{Scheduler}\\\textbf{Integration}} & \makecell{\textbf{Accuracy vs.}\\\textbf{Performance}\\\textbf{Analysis}} & \makecell{\textbf{Scheduler}
        \\\textbf{Aware}\\\textbf{Metrics}} \\
        \hline
        Park et al.~\cite{park2017runtime} & $\checkmark$ & $\times$ & $\times$ & $\times$ \\
        Wang et al.~\cite{wang2019novel} & $\checkmark$ & $\times$ & $\times$ & $\times$ \\
        Chen et al.~\cite{chen2020runtime} & $\checkmark$ & $\times$ & $\times$ & $\times$ \\
        Pumma et al.~\cite{pumma2017runtime} & $\checkmark$ & $\times$ & $\times$ & $\times$ \\
        Le Hai et al.~\cite{lehai2025hdem} & $\checkmark$ & $\times$ & $\times$ & $\times$ \\
        Romero-Ugalde et al~\cite{romerougalde2026evaluating} & $\checkmark$ & $\times$ & $\times$ & $\times$ \\
        Chen et al.~\cite{chen2023pc} & $\checkmark$ & $\times$ & $\times$ & $\times$ \\
        Yildirim et al.~\cite{yildirim2026predicting} & $\checkmark$ & $\times$ & $\times$ & $\times$ \\
        Liu et al.~\cite{liu2025ora}  & $\checkmark$ & $\times$ & $\times$ & $\times$ \\
        
        Chiang et al.~\cite{chiang2002impact} & $\times$ & $\checkmark$ & $\times$ & $\times$ \\
        Tsafrir et al.~\cite{tsafrir2007backfilling} & $\times$ & $\checkmark$ & $\times$ & $\times$ \\
        Savin et al.~\cite{savin2021influence} & $\times$ & $\checkmark$ & $\times$ & $\times$ \\
        Galleguillos et al.~\cite{galleguillos2017data} & $\times$ & $\checkmark$ & $\times$ & $\times$ \\
        
        Gaussier et al.~\cite{gaussier2015improving} & $\checkmark$ & $\checkmark$ & $\times$ & $\times$ \\
        Naghshnejad et al.~\cite{naghshnejad2018adaptive} & $\checkmark$ & $\checkmark$ & $\times$ & $\times$ \\
        Tanash et al.~\cite{tanash2019improving} & $\checkmark$ & $\checkmark$ & $\times$ & $\times$ \\
        Loreti et al.~\cite{loreti2025duration} & $\checkmark$ & $\checkmark$ & $\times$ & $\times$ \\
        Cunha et al.~\cite{cunha2023smdp} & $\times$ & $\checkmark$ & $\checkmark$ & $\times$ \\
        \hline
        \textbf{This work} & $\checkmark$ & $\checkmark$ & $\checkmark$ & $\checkmark$ \\
        \hline
    \end{tabular}
    \vspace*{1mm}
    \caption{Classification of related work in comparison to our contributions.}
    \label{tab:related_work_comparison}
\end{table}

Table~\ref{tab:related_work_comparison} summarizes the studies most directly related to HPC job duration prediction and scheduling according to four methodological dimensions: i) use of ML for job duration prediction, ii) integration of predictions into the scheduler, iii) explicit analysis of the relationship between prediction accuracy and scheduling performance, iv) proposal of scheduler-aware evaluation metrics. We can see that most existing studies do not explicitly investigate how prediction errors affect scheduling performance. The work of Cunha et al.~\cite{cunha2023smdp} is a lone exception, as they analyzed the effect of duration estimation within a reinforcement learning-based scheduling framework; however, they do not systematically compare ML-based duration predictors or propose scheduler-aware evaluation metrics.
Furthermore, existing studies rely predominantly on traditional prediction metrics, such as MAE, MAPE, or ranking-based measures, which -- while useful from an ML perspective -- provide limited insight into the scheduling consequences of prediction errors, as they do not explicitly account for job queue ordering, resource contention, job size, or blocking effects. 

To the best of our knowledge, no existing work combines i) a comprehensive and rigorous analysis of the relationship between prediction accuracy and scheduling performance across multiple predictors, scheduling policies, and workload characteristics, with ii) scheduler-aware metrics capable of explaining the observed scheduling behavior. This work addresses both aspects.

\section{Experimental Methodology}\label{sec:meth} 

\begin{figure*}
    \centering
    \includegraphics[width=.8\linewidth]{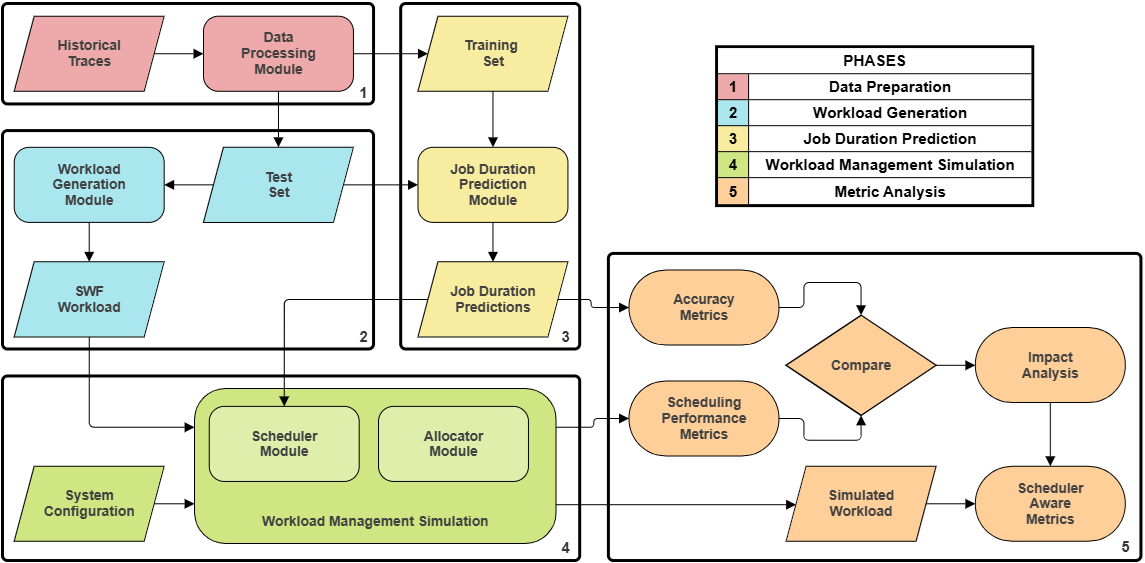}
    \caption{Experimental evaluation pipeline.}
    \label{fig:figure_1}
\end{figure*}

This section presents the methodology used to investigate how job duration prediction accuracy affects HPC scheduling performance.
We integrate multiple prediction methods into common scheduling policies and evaluate their impact through simulation.
To ensure reproducibility, the experimental framework, the data, and analysis scripts are publicly available.\footnote{\href{https://github.com/davide-leone/duration-prediction-accuracy-vs-scheduling-performance}{%
  \texttt{https://github.com/davide-leone/duration-prediction-accuracy-vs-}\\%
  \texttt{scheduling-performance}%
}} 

Figure~\ref{fig:figure_1} illustrates the evaluation pipeline, which consists of five phases: (1) data preparation, (2) workload generation, (3) job duration prediction, (4) workload management simulation, and (5) metrics analysis.
In the figure, parallelograms represent data artifacts, rectangles processing modules, and ovals evaluation metrics and analysis results.

Starting from real HPC workload traces, we prepare the datasets and generate workload scenarios with different levels of resource contention.
Multiple job duration predictors are then applied to the same workloads, and their predictions are stored for reuse across scheduling experiments. 
This ensures that differences in scheduling performance are attributable to the predictions themselves rather than to variations in the prediction process.
The generated prediction streams are then injected into multiple scheduling policies through a simulation framework reproducing workload management behavior.
Then, we jointly analyze prediction quality and scheduling outcomes, examining how prediction errors propagate through the scheduler and affect system-level performance. Lastly, these observations guide the definition of novel scheduler-aware metrics.

\subsection{Data Preparation}\label{subsec:data_preparation}

Experiments use two datasets derived from real HPC production systems:
\begin{itemize}
    \item PM100 \cite{antici2023pm100}, containing traces collected between May and October 2020 from the Marconi100 supercomputer,     characterized by relatively shorter jobs. 
    \item F-DATA \cite{antici2025fdata}, containing traces collected between March 2021 and April 2024 from the Fugaku supercomputer,    representing a larger and more recent environment with longer-running jobs.  
    Due to its size, prediction and scheduling consider only April 2022. 
    Additional months are used only to characterize the job bursts and calibrate the stress-test arrival rates.
\end{itemize}

Both datasets were lightly preprocessed to match the input requirements of the workload simulator that we chose. All experiments use AccaSim~\cite{galleguillos2019accasim}, a workload management simulator designed to evaluate HPC job dispatching policies using workload traces and configurable system parameters.
During the pre-processing phase we converted both datasets into the Standard Workload Format (SWF)\footnote{\url{https://www.cs.huji.ac.il/labs/parallel/workload/swf.html}} and applied a uniform data-cleaning pipeline as we removed jobs with zero duration or execution times exceeding their wall-time limit, treating them as system anomalies. Also, in F-DATA, multiple executions belonging to the same batch-processing campaign often shared the same \texttt{job\_id}. 
Since these jobs represent distinct executions of the same application, we applied an offset multiplier to repeated IDs to ensure uniqueness without altering the underlying workload. 
Lastly, we extracted additional features required for job duration prediction, better described in Section \ref{subsec:runtime_estimation}. 
To reflect realistic deployment conditions, we chronologically split both datasets by submission time, using earlier jobs for training and later jobs for testing. The split ratios are 70--30 for PM100 and 80--20 for F-DATA.
The smaller test allocation for F-DATA reflects its larger size and the substantial computational cost of repeatedly simulating its workloads: even with a 20\% test allocation, individual simulation runs require several hours on the machine used for the empirical evaluation.

Table~\ref{tab:datasets_stats} summarizes the datasets after data cleaning, which removed 8,718 jobs from PM100 and 32 from F-DATA. 
Both datasets contain a similar number of unique users, and, more importantly, a very high percentage of duplicate jobs, defined as a submission by the same user with identical resource requirements and duration.
This high density of repetitive patterns indicates that historical submission traits from individual users serve as a strong predictive signal for duration prediction and scheduling optimization. 
While this high prevalence of duplicate jobs likely simplifies the learning task, it does not undermine our evaluation, which focuses on how differences in prediction accuracy affect downstream scheduling performance rather than on the prediction mechanisms themselves.

\begin{table}[htbp]
    \centering
    \fontsize{6}{7}\selectfont
    \setlength{\tabcolsep}{3pt}
    \begin{tabular}{lcccc}
        \toprule
        \textbf{Dataset} &
        \textbf{Training} &
        \textbf{Test} &
        \textbf{Unique Users} &
        \textbf{Duplicate (\%)} \\
        \midrule
        PM100  & 155,764 & 66,756 & 473 & 57.77 \\
        F-DATA & 339,504 & 84,877 & 491 & 76.58 \\
        \bottomrule
    \end{tabular}
    \vspace*{1mm}
    \caption{Job composition of PM100 and F-DATA after preprocessing.}
    \label{tab:datasets_stats}
\end{table}

Since the train-test split follows temporal order, the two sets may exhibit different job distributions. 
Table~\ref{tab:runtime_stats} summarizes their main statistics.
PM100 contains slightly longer jobs in the training set, whereas its test set includes a higher proportion of very short jobs.
Conversely, in F-DATA the test set contains significantly longer jobs, with both the mean and median duration increasing markedly. These differences indicate a temporal shift in workload characteristics, reflecting the challenges faced by prediction models deployed in production HPC environments.

\begin{table}[!htbp]
    \centering
    \fontsize{6}{7}\selectfont
    \begin{tabular}{lrrrr}
        \toprule
        & \multicolumn{2}{c}{\textbf{PM100}}
        & \multicolumn{2}{c}{\textbf{F-DATA}} \\
        \cmidrule(lr){2-3} \cmidrule(lr){4-5}
        \textbf{Statistic}
        & \textbf{Train}
        & \textbf{Test}
        & \textbf{Train}
        & \textbf{Test} \\
        \midrule
        Mean    & 5,398.25 & 4,136.40 & 4,261.92 & 8,748.28 \\
        Std Dev & 15,656.62 & 13,177.13 & 17,163.71 & 20,889.93 \\
        Min     & 1.00 & 1.00 & 1.00 & 1.00 \\
        25\%    & 29.00 & 1.00 & 92.00 & 177.00 \\
        50\%    & 205.00 & 27.00 & 241.00 & 3,605.00 \\
        75\%    & 1,718.25 & 1,666.00 & 2,126.00 & 12,579.00 \\
        Max     & 86,381.00 & 86,395.00 & 259,185.00 & 257,966.00 \\
        \bottomrule
    \end{tabular}
    \vspace*{1mm}
    \caption{Statistical analysis of the job duration values (in seconds) of PM100 and F-DATA.
    }
    \label{tab:runtime_stats}
\end{table}

For further analysis, we classify test jobs into three duration classes (Short, Medium, and Long) and three size classes (Small, Medium, and Large), based on duration and node occupancy, respectively. To enable meaningful comparisons across systems of different scales, duration and size thresholds are defined relative to each system's limits.
PM100 contains predominantly short and small jobs (58.42\% and 88.56\%, respectively), whereas F-DATA has a higher proportion of medium-duration jobs (52.65\%) and medium-to-large jobs (40.74\%), compared to PM100 (31.79\% and 11.43\%, respectively). These differences provide complementary evaluation scenarios, with distinct duration and resource-demand profiles.

\subsection{Workload Generation}\label{subsec:workload_generation}

\begin{figure}
    \centering
    \begin{subfigure}[t]{0.9\linewidth}
        \centering
        \includegraphics[width=\linewidth]{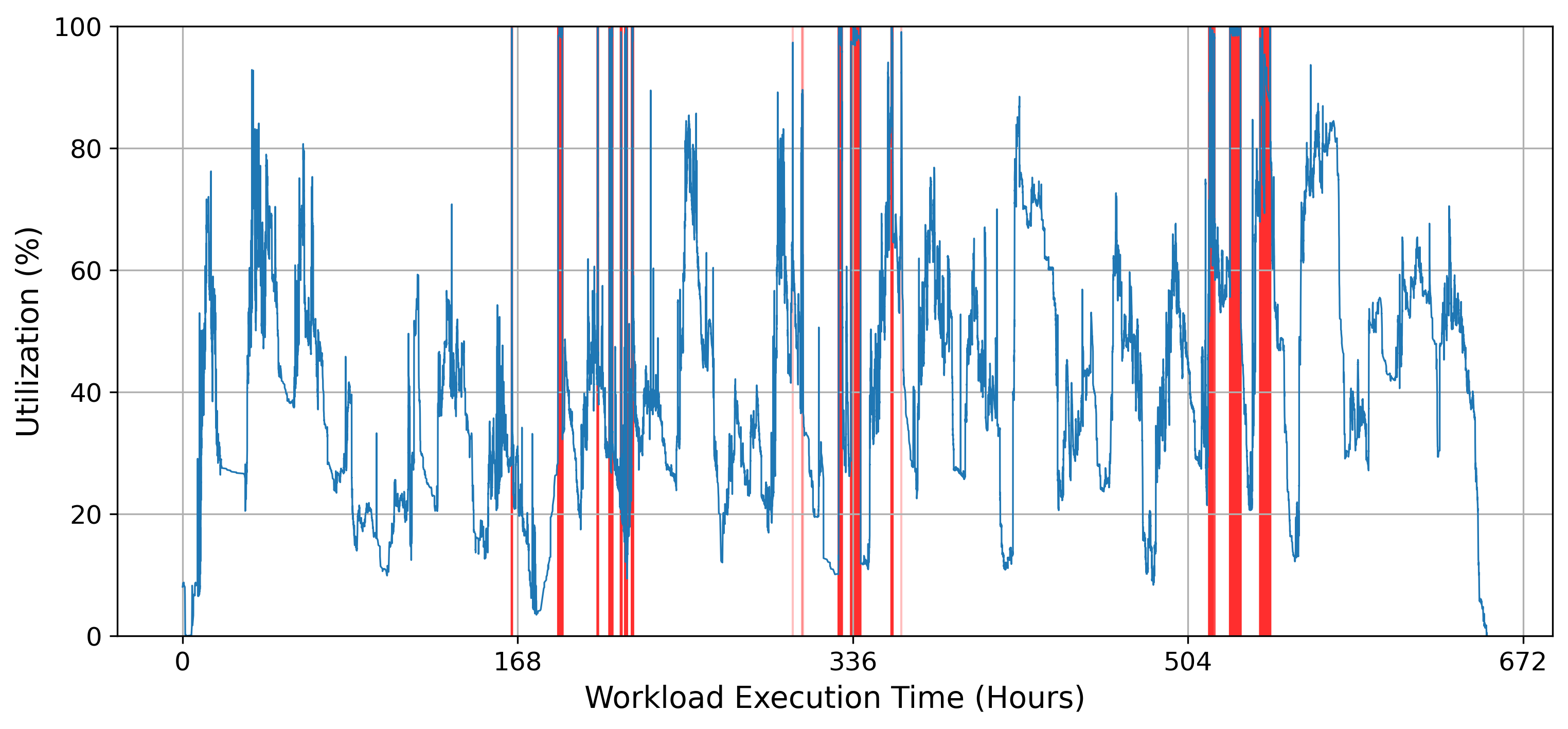}
        \caption{Low-load conditions.}
        \label{fig:figure_2_a}
    \end{subfigure}
    \hfill
    \begin{subfigure}[t]{0.9\linewidth}
        \centering
        \includegraphics[width=\linewidth]{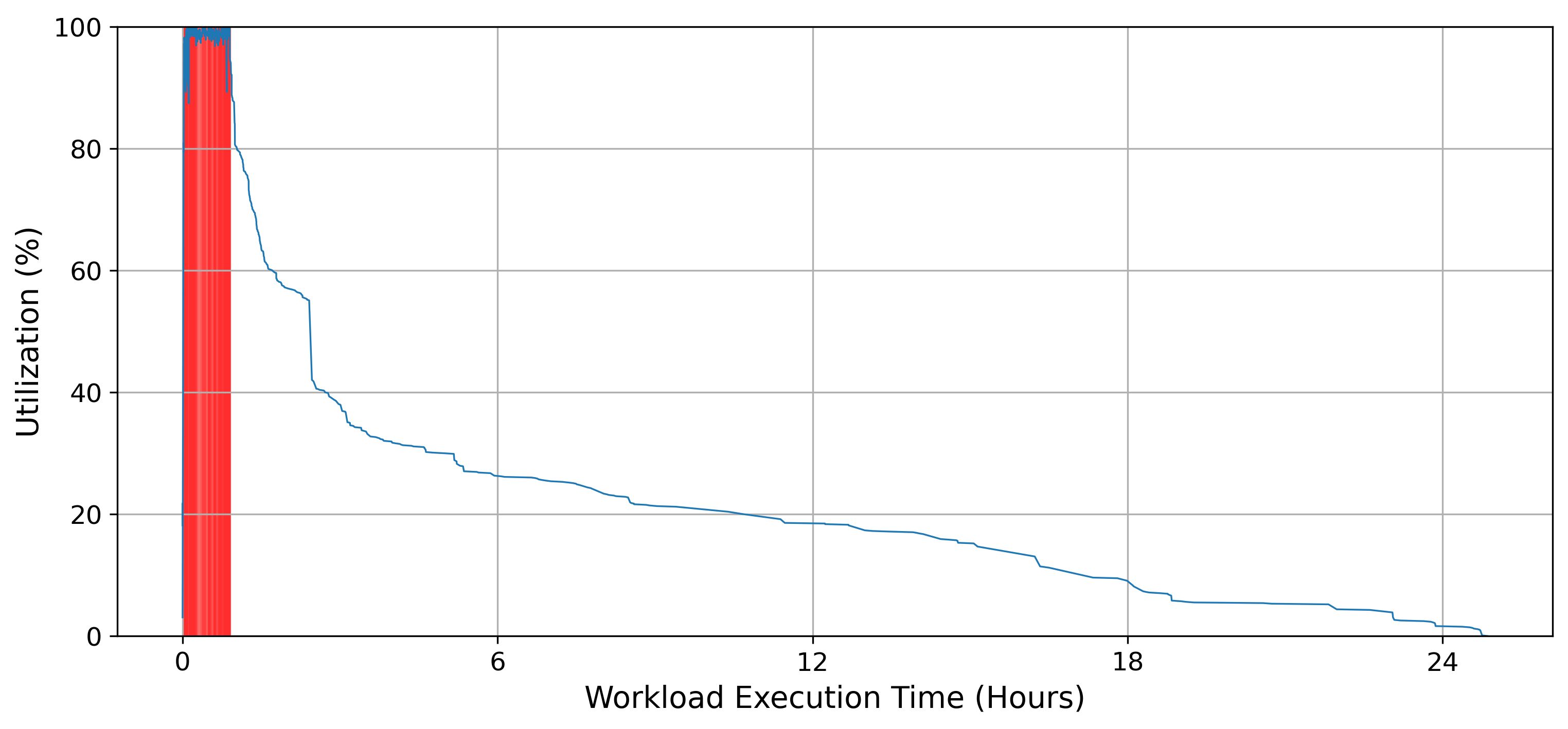}
        \caption{High-load conditions.}
        \label{fig:figure_2_b}
    \end{subfigure}
    \caption{System utilization over time for PM100 under different workload conditions, with red-colored regions indicating non-empty queue periods.}
    \label{fig:figure_2}
\end{figure}

When HPC systems operate under low-load conditions, job duration prediction has limited influence on scheduling performance because jobs generally start shortly after submission. Consequently, performance metrics remain close to their optimal values. 
Figure~\ref{fig:figure_2_a} illustrates this behavior: the queue remains empty (white regions) most of the time, with waiting periods (red region) occurring only when system utilization approaches saturation. 
Conversely, as shown in Figure~\ref{fig:figure_2_b}, high-intensity scenarios rapidly saturate the system, causing jobs to accumulate in the queue and amplifying the impact of prediction accuracy on scheduling performance.

To expose the effect of prediction accuracy, we consider both realistic workloads and \textit{controlled stress tests}, in which job arrivals are artificially concentrated within short time windows to induce resource contention. 
We identify periods of intense activity in the original traces and select five-minute windows with high submission rates. 
The busiest five-minute windows contain 2,057 jobs in PM100 and 2,885 jobs in F-DATA from April 2022. For context, other months in F-DATA exhibit more extreme bursts, reaching 20,839 submissions in five minutes in October 2023.
These observations provide a reference for calibrating the stress tests.
 
For each dataset, we generate five heavy workloads by randomly sampling jobs from the test set and and compressing their submission times into batches arriving every second over five minutes.
This produces workloads of 1,800 jobs for PM100 and 18,000 jobs for F-DATA, which corresponds to roughly 90\% of the peaks observed in the real datasets.
These heavy workloads are not exact replays of historical bursts: resampling preserves the distribution of job characteristics, while compressing their arrival times deliberately amplifies contention. This lets us study how prediction errors affect scheduling under saturation, at the cost of not preserving all temporal correlations in the original trace.
\begin{table}[!htbp]
    \centering
    \fontsize{6}{7}\selectfont
    \setlength{\tabcolsep}{3 pt}
        \begin{tabular}{lllcrc}
        \hline
        \textbf{Scenario} & \textbf{Dataset} & \makecell{\textbf{Submission}\\\textbf{Rate}} & 
                \textbf{\#Workloads} & 
                \textbf{\#Jobs} & 
         \makecell{\textbf{Time Window}\\\textbf{(dd-hh:mm)}}\\
        \hline
        M-LR & PM100  & Low & 1 & 66,756  & 27-05:55 \\
        M-HR & PM100  & High & 5 & 1,800  & 00-00:05  \\
        F-LR & F-DATA & Low & 1 & 84,877 & 06-05:42  \\
        F-HR & F-DATA & High & 5 &  18,000 & 00-00:05 \\
        \hline
        \end{tabular}
    \vspace*{1mm}
    \caption{Workload scenarios used in the experiments.}
    \label{tab:scenarios}
\end{table}

We consider four scenarios (Table~\ref{tab:scenarios}). 
\textsc{M-LR} and \textsc{F-LR} correspond to the original test sets, representing historical submission rates over extended periods. 
\textsc{M-HR} and \textsc{F-HR} correspond to the synthetic workloads, concentrating arrivals into five-minute intervals to induce high contention\footnote{This form of stress test is particularly useful for PM100, as the system was somewhat underutilized during the monitored period}.

\subsection{Job Duration Prediction Methods}\label{subsec:runtime_estimation}

We focus on ML-based prediction methods spanning tree-based learning, polynomial regression, distance-based learning, and retrieval-augmented language models. We selected these methods to produce qualitatively different error profiles, rather than to exhaustively represent the state of the art.  All models operate \textit{online}: jobs are processed sequentially according to submission time, and models are updated as new data become available. We considered:

\begin{itemize}
    \item \textbf{Decision Tree (DT).}  
    Non-parametric model that recursively partitions the feature space into regions associated with similar target values~\cite{breiman1984classification}. We adopt an online variant, periodically retrained from scratch after accumulating a predefined batch of new samples.
    An optional sliding window limits the retained history, allowing adaptation to workload changes.
    \item \textbf{Ridge Normalized Polynomial (RNP).}  
    Model that combines polynomial feature expansion (degree 2) with ridge regression~\cite{hoerl1970ridge} using $\ell_2$ regularization. Like DT, the model is periodically retrained on accumulated samples, optionally restricted to a recent history window, allowing it to capture non-linear relationships while limiting overfitting.
    \item \textbf{$k$-Nearest Neighbors (KNN).}  
    Instance-based learning method~\cite{hastie2009elements} that predicts duration through a distance-weighted average of the $k$ most similar historical jobs. It maintains an incrementally updated buffer of past observations, using standardized features for distance computation. Unlike DT and RNP, it requires no explicit retraining, although its computational cost increases with the retained history.
    \item \textbf{Retrieval-Augmented Language Model.}  
    Simplified retrieval-augmented baseline inspired by ORA \cite{liu2025ora}. Unlike the original, which also exploits script content and diff-based contextual learning, our implementation uses only job metadata and historical user features.
    Each incoming job is converted into a textual description, and the top-$k$ most similar historical jobs are retrieved from a vector database using embedding-based similarity. The retrieved examples provide context to the language model, which outputs a single duration estimate.
    Invalid outputs trigger a fallback based on the average duration of retrieved jobs. Newly observed jobs are subsequently added to the database to support online adaptation.
\end{itemize}

We also consider three baselines: (i) the user-provided wall-time estimate, (ii) a history-based heuristic that predicts duration as the average duration of the user's previously executed jobs, falling back to the user estimate when no history is available, and (iii) the actual job duration, representing perfect prediction accuracy.
The data-driven models use job submission metadata and historical user behavior (Table \ref{tab:feature_sets}). 
Features include requested resources (nodes, CPUs, GPUs, and memory), wall-time limit, Quality of Service (QoS), and user-specific execution history, including recent job durations and averages over different historical windows.

\begin{table}[!htbp]
    \centering
    \fontsize{6}{7}\selectfont
    \renewcommand{\arraystretch}{1.4}
    \begin{tabular}{|l|p{4.4cm}|}
        \hline
        \textbf{Feature Name} & \textbf{Description} \\
        \hline
        User ID & Unique identifier of the user submitting the job. \\ \hline
        Requested number of nodes & Number of compute nodes requested by the user. \\ \hline
        Requested number of CPUs & Number of CPU cores requested per node. \\ \hline
        Requested number of GPUs & Number of GPUs requested per node. \\ \hline
        Requested memory & Total amount of memory requested for the job. \\ \hline
        Requested time & Wall-time limit specified by the user. \\ \hline
        Requested QoS & Requested quality of service level. \\ \hline
        
        Prev. duration 1 & Duration of the most recent job submitted by the user. \\ \hline
        Prev. duration 2 & Duration of the second most recent job submitted by the user. \\ \hline
        Prev. duration 3 & Duration of the third most recent job submitted by the user. \\ \hline
        Avg. duration 2 & Average duration of the last two jobs submitted by the user. \\ \hline
        Avg. duration 3 & Average duration of the last three jobs submitted by the user. \\ \hline
        Avg. duration all & Average duration of all previously executed jobs from the same user. \\
        \hline
    \end{tabular}
    \vspace*{1mm}
    \caption{Features used by the data-driven models for job duration prediction.}
    \label{tab:feature_sets}
\end{table}

\paragraph{\textbf{Implementation.}}

Prediction models are implemented in Python using standard ML libraries: DT, RNP, and KNN models using \texttt{scikit-learn}, while LLM uses \texttt{LangChain}\footnote{\url{https://www.langchain.com/}} and a local large language model backend. The LLM predictor relies on the Chroma vector database\footnote{\url{https://www.trychroma.com/}} for retrieval and uses the instruction-tuned \texttt{qwen2.5:7b-instruct} model\footnote{\url{https://qwen.ai/blog?id=qwen2.5}} executed locally through Ollama.\footnote{\url{https://ollama.com/}}

Feature preprocessing is model-dependent. DT operates on the original numerical without normalization, whereas RNP applies a degree-2 polynomial expansion followed by \texttt{StandardScaler}.
KNN also uses standardized features to ensure meaningful distance computation in the feature space. Categorical attributes, including QoS levels and user ID, are encoded numerically prior to training. 

DT and RNP are retrained after every 50 newly observed samples, without sliding-window truncation unless otherwise specified.
RNP uses ridge regularization with $\alpha=0.01$. 
KNN uses distance-weighted neighbors with Euclidean distance and maintains a bounded buffer of up to 200,000 historical samples.
The number of neighbors $k$ is selected independently for each dataset through a coarse-to-fine validation search minimizing MAE; the resulting values are $k=202$ for PM100 and $k=203$ for F-DATA. 

For the LLM, jobs are embedded using the \texttt{nomic-embed-} \texttt{text} embedding model~\cite{nussbaum2025}, with embeddings indexed in \texttt{Chroma} and retrieval orchestrated through \texttt{LangChain}. 
The retrieval stage performs user-filtered similarity search with $k=5$. The prompt follows the structure of ORA~\cite{liu2025ora}, adapted to omit script-related information.
We use \texttt{qwen2.5:7b-} \texttt{instruct} with temperature $=0.1$ to improve output stability. 
Unlike the original ORA, which uses \texttt{qwen2.5:14b} and $k=7$, we adopt a smaller model and lower retrieval depth to accommodate our computational constraints. 
Predictions are extracted from generated text using regular expressions.

These hyperparameters were selected after preliminary and empirical evaluation on the target workloads; unless otherwise stated, all other hyperparameters follow library and framework defaults. 

\paragraph{\textbf{Experimental Protocol.}}

For each incoming job, the predictor estimates its duration using \textit{only information available at submission time}. Once its actual duration becomes available, the observation is incorporated into the model according to its update strategy. This protocol prevents future information leakage while allowing adaptation to evolving workloads (reflecting realistic deployment conditions).

To isolate the effect of prediction errors from scheduler-specific feedback, we generate a fixed prediction stream for each workload and replay it across all scheduling policies. 
Predictions are precomputed before simulation because jobs receive dedicated cores; therefore, their durations are independent of scheduling time and interference from concurrent jobs.
Given fixed workloads and prediction files, simulations are deterministic, isolating the effect of prediction accuracy while keeping all other scheduling components fixed.

\subsection{Workload Management Simulation}

To evaluate the impact of job duration predictions on scheduling behavior, we consider three widely used HPC scheduling policies: 

\begin{itemize}
    \item \textbf{Shortest Job First (SJF)}, which prioritizes jobs with the shortest predicted duration.
    \item \textbf{EASY Backfilling (EASY-BF)}~\cite{tsafrir2007backfilling}, an extension of first-come, first-served that allows smaller jobs to bypass queued jobs when resources are available, provided that the first job's reservation is preserved.
    \item \textbf{Priority Rule-Based (PRB)}, another extension of first-come, first-served that sorts jobs by priority.
    In our case, following ~\cite{borghesi2015power}, jobs approaching their expected waiting time are prioritized, with ties broken by the product of a job’s resource requirement and predicted duration.
    We approximate expected waiting time as the mean waiting time across training jobs.
    Under this configuration, PRB effectively implements a \textit{longest-wait-first} heuristic with a \textit{smallest-area-first} tiebreaker, favoring jobs with smaller values of resource requirement $\times$ predicted duration.
\end{itemize}

Unless otherwise stated, we use AccaSim's implementations of these policies together with its BestFit resource allocation strategy, which minimize resource fragmentation. 
For each arriving job, the selected predictor replaces the user-provided wall-time estimate used by the scheduler.
All scenarios use system configurations reflecting the actual capacity of each infrastructure: 980 nodes for Marconi100 and 158,976 nodes for Fugaku.

\subsection{Metrics Analysis}

To evaluate prediction quality, we consider four complementary metrics capturing both numerical accuracy and ranking quality:

\begin{itemize}
    \item \textbf{Mean Absolute Error (MAE)}, measuring the average absolute difference between predicted and actual durations.
    \item \textbf{Mean Absolute Percentage Error (MAPE)}, expressing prediction errors relative to actual durations.
    \item \textbf{Estimation Accuracy (EA)}, measuring the symmetric relative closeness of predicted ($\hat{d}_i$) and actual ($d_i$) durations: 
    \begin{equation}
        \text{EA} = \frac{1}{N} \sum_{i=1}^{N}
        \begin{cases}
        \frac{\hat{d}_i}{d_i} & \text{if } \hat{d}_i \leq d_i \\
        \frac{d_i}{\hat{d}_i} & \text{otherwise}
        \end{cases}
    \label{eq:eq_1}
    \end{equation}
    The value ranges in $(0,1]$ and penalizes overestimation and underestimation equally in relative terms.
    \item \textbf{Kendall's $\tau$ rank correlation (TAU)}, measuring how well the predicted durations preserve the ordering induced by actual durations. This metric is not commonly used, but is particularly relevant to SJF, which rely on relative ordering rather than absolute values.
\end{itemize}

Unlike most prior studies, we also distinguish between \textit{overestimation} ($\hat{d}_i > d_i$), \textit{underestimation} ($\hat{d}_i < d_i$), and exact predictions, reporting both their proportions and corresponding MAE.
This distinction matters because error type can affect scheduling differently: overestimation may delay execution or reduce backfilling opportunities, whereas underestimation can cause jobs to exceed reserved slots, delaying subsequent jobs and increasing contention.

Additionally, prediction errors may have different consequences depending on job characteristics. Errors affecting short jobs can alter queue dynamics and backfilling opportunities, while inaccurate estimates for large jobs may block substantial resources and affect more competing jobs.
While both dimensions are important, isolating these effects for duration is crucial; therefore, we compute the above statistics separately for each duration class (short, medium, long) defined in Section~\ref{subsec:data_preparation}, allowing us to investigate whether inaccuracies affecting short or long jobs have different consequences for scheduling performance. 

Scheduling performance is evaluated using the metrics introduced in Section~\ref{sec:back_and_rel}: AWT and ASD. The slowdown of job $j$ is defined as
        $\frac{wt_j + d_j}{d_j}$,
where $wt_j$ is the waiting time and $d_j$ is its duration. This metric penalizes delays more severely for short jobs, making it particularly relevant for user-perceived performance.
We also considered throughput, measured as jobs completed per hour. However, especially in the more relevant high-load scenarios, this metric is largely dominated by a small number of very long jobs and shows limited variation across scheduling policies. We therefore exclude it from the main analysis.

Lastly, we use visualizations alongside numerical results to examine whether improvements in prediction accuracy translate into consistent scheduling gains and identify the conditions under which this relationship holds. Guided by these observations, we derive scheduler-aware impact metrics that quantify how prediction errors distort queue ordering, accounting for ordering inversions, queue composition, and resource contention.

\section{Experimental Evaluation}\label{sec:results}

In this section, we present the results obtained using our experimental methodology. The evaluation is structured around three research questions:

\begin{itemize}
    \item \textbf{RQ1:} To what extent do improvements in prediction accuracy translate into scheduling gains, and how does this relationship vary across policies, workloads, and system loads?
    \item \textbf{RQ2:} Which types of prediction errors have the greatest impact on scheduling performance, and under which conditions do they become critical?
    \item \textbf{RQ3:} How can we better capture the relationship between job duration prediction and scheduling outcomes, moving toward a more direct characterization?
\end{itemize}

We first discuss, in Section~\ref{sec:results_0}, the prediction accuracy and error characteristics of the considered predictors. We then address RQ1 and RQ2 in Sections~\ref{sec:results_1} and~\ref{sec:results_2}, respectively. The final part of the analysis, addressing RQ3 through the introduction and evaluation of the proposed scheduler-aware metrics, is presented separately in Section~\ref{sec:results_3} and Section~\ref{sec:results_4}.

\subsection{Prediction Accuracy and Error Characteristics}
\label{sec:results_0}

Since error direction and magnitude may affect scheduling differently, we examine overestimation and underestimation alongside aggregate accuracy metrics. Table~\ref{tab:accuracy_all_jobs} reports the results for both datasets.
\begin{table}[!htbp]
    \fontsize{6}{7}\selectfont
    \centering
    \setlength{\tabcolsep}{3pt}
    \begin{subtable}{\columnwidth}
        \centering
        \begin{tabular}{lrrrrrr}
            \toprule
            \textbf{Metric} & \textbf{User} & \textbf{Heuristic} & \textbf{DT} & \textbf{RNP} & \textbf{KNN} & \textbf{LLM} \\
            \midrule
            MAE (hh:mm:ss) & 15:40:16 & 01:01:35 & 00:56:07 & 01:15:06 & 00:59:17 & 00:06:34 \\
            \midrule
            MAE & 56416.20 & 3695.93 & 3367.51 & 4506.40 & 3557.57 & 394.74 \\
            MAPE ($\times 10^3$) & 2999.34 & 53.28 & 3.90 & 12.23 & 96.50 & 1.62 \\
            EA & 0.107 & 0.248 & 0.578 & 0.563 & 0.276 & 0.686 \\
            Kendall's $\tau$ & -0.442 & 0.321 & 0.670 & 0.550 & 0.227 & 0.747 \\
            \midrule
            \% Over & 1.000 & 0.759 & 0.428 & 0.362 & 0.800 & 0.409 \\
            \% Under & 0.000 & 0.240 & 0.377 & 0.394 & 0.196 & 0.104 \\
            \% Exact & 0.000 & 0.002 & 0.196 & 0.245 & 0.004 & 0.486 \\
            MAE (Over) & 56416.20 & 2096.92 & 3262.77 & 7738.09 & 3009.03 & 499.48 \\
            MAE (Under) & 0.00 & 8785.64 & 5234.75 & 4337.12 & 5871.91 & 1827.21 \\
            \bottomrule
        \end{tabular}
        \caption{PM100 dataset.}
    \end{subtable}
    
    \vspace{1mm}
    
    \begin{subtable}{\columnwidth}
        \centering
        \begin{tabular}{lrrrrrr}
            \toprule
            \textbf{Metric} & \textbf{User} & \textbf{Heuristic} & \textbf{DT} & \textbf{RNP} & \textbf{KNN} & \textbf{LLM} \\
            \midrule
            MAE (hh:mm:ss) & 03:37:09 & 01:14:20 & 00:46:55 & 00:56:08 & 00:38:41 & 00:28:18 \\
            \midrule
            MAE & 13029.47 & 4460.03 & 2815.97 & 3368.11 & 2321.61 & 1698.66 \\
            MAPE ($\times 10^3$) & 16.60 & 5.70 & 1.18 & 2.08 & 4.24 & 2.02 \\
            EA & 0.416 & 0.531 & 0.686 & 0.633 & 0.732 & 0.852 \\
            Kendall's $\tau$ & 0.680 & 0.603 & 0.740 & 0.682 & 0.798 & 0.862 \\
            \midrule
            \% Over & 1.000 & 0.574 & 0.455 & 0.471 & 0.404 & 0.382 \\
            \% Under & 0.000 & 0.425 & 0.488 & 0.501 & 0.534 & 0.322 \\
            \% Exact & 0.000 & 0.002 & 0.057 & 0.027 & 0.062 & 0.296 \\
            MAE (Over) & 13029.48 & 2579.51 & 2143.23 & 3987.71 & 2146.39 & 2463.74 \\
            MAE (Under) & 0.00 & 7017.60 & 3775.33 & 2969.00 & 2723.33 & 2347.13 \\
            \bottomrule
        \end{tabular}
        \caption{F-DATA dataset.}
    \end{subtable}
    
    \caption{Accuracy and error characteristics across prediction methods, aggregated over the full job population.}
    \label{tab:accuracy_all_jobs}
\end{table}
On PM100, all data-driven methods substantially outperform user estimates. 
Among classical models, DT achieves the best trade-off (MAE $\approx$ 3,367 and $\tau = 0.670$), followed by KNN and RNP; the heuristic baseline also provides a marked improvement over user estimates.
LLM performs best overall, reducing MAE by almost an order of magnitude ($\approx$ 395 seconds), and achieving the highest EA (0.686) and rank correlation.

On F-DATA, KNN provides the best balance among classical models, with the lowest MAE ($\approx$ 2,321) and the highest values of EA and Kendall's $\tau$ ($0.798$). 
DT is also competitive, while RNP achieves moderate numerical accuracy but poorer ranking quality.
LLM remains the strongest predictor (MAE $\approx$ 1,698 and $\tau = 0.862$), but its advantage over simpler models is smaller compared to PM100. In general, these results suggest that workload characteristics strongly influence the relative performance of prediction methods: the shorter, more homogeneous PM100 jobs may favor retrieval-based prediction, whereas F-DATA's greater diversity reduces this advantage, even though prediction accuracy remains high overall.

Beyond aggregate metrics, Table~\ref{tab:accuracy_all_jobs} also highlights biases in predictions.
User estimates always overestimate, reflecting the use of requested wall times as upper bounds. The heuristic also overestimates in many cases, but less systematically.
DT and RNP show more balanced error directions, while KNN tends to overestimate on PM100 and underestimate on F-DATA. In contrast, LLM exhibits by far the highest fraction of exact predictions (up to 48.6\% on PM100), indicating a better ability to capture precise duration values.
The magnitude of errors differs also by direction: underestimation errors are generally larger than overestimation errors, with the exception of LLM on F-DATA and RNP on both datasets.

An important observation is that prediction errors exhibit distinct patterns across job duration classes. For short jobs, overestimation is common and can be especially detrimental due to the sensitivity of short jobs to scheduling delays. The LLM significantly reduces this effect, achieving a higher proportion of exact predictions. For medium jobs, errors are more balanced, although their magnitude and direction vary across methods and datasets. Both over- and underestimation can be problematic, since a large error could cause a medium job to start before shorter jobs or after longer ones, adversely disrupting job ordering and resource availability expectations. For long jobs, underestimation becomes more prevalent, particularly for the Heuristic, DT, and KNN methods. Such errors (often exceeding 20,000 seconds) can lead schedulers to expect its resources to free up sooner than they actually do, potentially delaying subsequently scheduled jobs.
Overall, prediction methods exhibit different error profiles across workload characteristics. Aggregate accuracy alone therefore provides an incomplete picture, as overestimation and underestimation can have distinct implications for scheduling performance.

\subsection{From Prediction Accuracy to Scheduling Performance}
\label{sec:results_1}

\begin{table}[!htbp]
    \tiny
    \renewcommand{\arraystretch}{1.4}
    \setlength{\tabcolsep}{3.5pt}
    \centering
    \begin{tabular}{|l|l|r|r|r|r|r|r|r|r|r|r|}
        \hline
        \textbf{Scheduling} 
         & \textbf{Prediction} & \multicolumn{2}{c|}{\textbf{(a) M-LR}} 
           & \multicolumn{2}{c|}{\textbf{(b) M-HR}} 
           & \multicolumn{2}{c|}{\textbf{(c) F-LR}} 
           & \multicolumn{2}{c|}{\textbf{(d) F-HR}} \\
        \cline{3-4}  \cline{5-6}  \cline{7-8}  \cline{9-10} 
        \textbf{Policy} & \textbf{Method} 
        & \textbf{AWT} & \textbf{ASD}
        & \textbf{AWT} & \textbf{ASD}
        & \textbf{AWT} & \textbf{ASD}
        & \textbf{AWT} & \textbf{ASD} \\
        \hline
        
        \multirow{6}{*}{SJF} 
         & User      & 1.057 & 2.322 & 3.262 & 673.990 & 1.148 & 1.903 & 1.230 & 32.308 \\
         & Heuristic & 1.125 & 1.767 & 2.000 & 232.600 & 0.538 & 1.526 & 1.279 & 36.344 \\
         & DT        & 1.088 & 1.658 & 1.315 & 7.230   & 1.213 & 1.544 & 1.714 & 11.468 \\
         & RNP       & 1.080 & 1.644 & 2.022 & 88.400  & 0.836 & 1.798 & 1.930 & 42.278 \\
         & KNN       & 1.098 & 2.315 & 1.825 & 212.200 & 1.150 & 1.412 & 1.080 & 21.574 \\
         & LLM       & 1.093 & 1.431 & 1.051 & 4.470   & 0.886 & 1.167 & 1.049 & 9.958 \\
        
        \hline
        
        \multirow{6}{*}{EASYBF} 
         & User      & 1.000 & 1.000 & 1.000 & 1.000 & 1.000 & 1.000 & 1.000 & 1.000 \\
         & Heuristic & 1.000 & 1.000 & 1.000 & 1.000 & 1.000 & 1.000 & 1.000 & 1.000 \\
         & DT        & 1.000 & 1.000 & 1.000 & 1.000 & 1.000 & 1.000 & 0.997 & 0.998 \\
         & RNP       & 0.996 & 0.989 & 0.986 & 0.993 & 0.997 & 1.000 & 1.008 & 1.009 \\
         & KNN       & 1.000 & 1.000 & 1.000 & 1.000 & 1.000 & 1.000 & 1.000 & 1.000 \\
         & LLM       & 1.000 & 1.000 & 1.000 & 1.000 & 1.000 & 1.000 & 1.000 & 1.000 \\
        
        \hline
        
        \multirow{6}{*}{PRB} 
         & User      & 1.092 & 1.271 & 1.016 & 1.017 & 1.001 & 1.000 & 0.998 & 0.998 \\
         & Heuristic & 1.095 & 1.304 & 1.007 & 1.009 & 1.001 & 1.000 & 1.001 & 1.001 \\
         & DT        & 1.094 & 1.290 & 1.015 & 1.021 & 1.001 & 1.000 & 1.013 & 1.015 \\
         & RNP       & 1.092 & 1.285 & 1.005 & 1.010 & 1.001 & 1.000 & 1.002 & 1.001 \\
         & KNN       & 1.090 & 1.295 & 0.997 & 1.000 & 1.000 & 1.000 & 1.000 & 0.999 \\
         & LLM       & 1.094 & 1.285 & 1.002 & 1.000 & 1.001 & 1.000 & 1.006 & 1.007 \\
        
        \hline
    \end{tabular}
    \vspace*{1mm}
    \caption{
     Normalized AWT and ASD by scheduling policy and prediction method across all workload scenarios.
    }
    \label{tab:relative-awt-asd}
\end{table}

This section addresses \textbf{RQ1}. Table~\ref{tab:relative-awt-asd} reports AWT and ASD normalized with respect to the metrics obtained using actual durations (Actual).
An initial comparison to Table~\ref{tab:accuracy_all_jobs} highlights a nuanced relationship between prediction accuracy and scheduling performance, which depends on the considered scheduling policy and workload scenario. Ratios below 1 indicate that, for a given policy, imperfect predictions can occasionally induce a queue ordering with lower AWT or ASD than the ordering obtained using actual durations. 
SJF exhibits the highest sensitivity to prediction quality. 
Under high load (M-HR and F-HR), poor predictions substantially increase waiting times and slowdowns, while better predictions can yield substantial gains.
This follows from SJF's direct reliance on predicted duration for job prioritization.
In contrast, EASY-BF is remarkably robust: most configurations perform near-optimally (ratio $\approx 1$), with only marginal deviations for specific predictors under heavy loads (e.g., RNP). This stability stems from the backfilling mechanism, where duration predictions are secondary and are used primarily to calculate availability windows rather than to dictate absolute job priority.
Lastly, PRB demonstrates intermediate sensitivity because, as described in Section~\ref{sec:meth}, predicted duration is only a secondary tiebreaker after expected waiting time.

\begin{table}[!htbp]
    \fontsize{6}{7}\selectfont
    \renewcommand{\arraystretch}{1.4}
    \setlength{\tabcolsep}{3.5pt}
    \centering
    \begin{tabular}{|l|l|r|r|r|r|r|r|}
        \hline
        \textbf{Workload} 
         & \textbf{Scheduling} 
           & \multicolumn{2}{c|}{\textbf{User}} 
           & \multicolumn{2}{c|}{\textbf{Actual}} 
           & \multicolumn{2}{c|}{\textbf{Best Prediction}} \\
        \cline{3-4}  \cline{5-6}  \cline{7-8} 
        \textbf{Scenario} & \textbf{Policy} & \textbf{AWT} & \textbf{ASD}
        & \textbf{AWT} & \textbf{ASD}  & \textbf{AWT} & \textbf{ASD} \\
        \hline
        
        \multirow{3}{*}{M-LR} 
         & SJF     & 314.56 & 3.39 & 297.49 & 1.46 & 314.56 & 2.09 \\
         & EASY-BF & 312.48 & 2.66 & 312.48 & 2.66 & 311.29 & 2.63 \\
         & PRB     & 310.63 & 2.63 & 284.40 & 2.07 & 309.96 & 2.63 \\
        
        \hline
        
        \multirow{3}{*}{M-HR} 
         & SJF     & 1777.46 & 962.84 & 544.96  &   1.43 &  572.71 &   6.34 \\
         & EASY-BF & 1031.98 & 329.30 & 1031.98 & 329.30 & 1017.07 & 326.90 \\
         & PRB     & 1045.10 & 335.14 & 1028.93 & 329.65 & 1025.86 & 329.68 \\
            
        \hline
        
        \multirow{3}{*}{F-LR} 
         & SJF     & 522.85 & 2.17 & 514.21 & 2.13 & 494.76 & 2.17 \\
         & EASY-BF & 212.34 & 1.50 & 212.34 & 1.50 & 211.94 & 1.50 \\
         & PRB     & 211.98 & 1.50 & 211.79 & 1.50 & 211.81 & 1.50 \\
        
        \hline

        \multirow{3}{*}{F-HR} 
         & SJF     & 7251.17 & 61.90 & 5894.52 &  1.92 & 6180.99 & 19.08 \\
         & EASY-BF & 5881.32 & 85.41 & 5881.32 & 85.41 & 5866.48 & 85.25 \\
         & PRB     & 5808.35 & 83.95 & 5817.55 & 84.15 & 5808.35 & 83.95 \\
        
        \hline
    \end{tabular}
    \vspace*{1mm}
    \caption{
     Raw AWT and ASD per scheduling policy and workload scenario, using user estimate, actual duration, and the best-performing predictor.
    }
    \label{tab:best_policy_results}
\end{table}

While Table \ref{tab:relative-awt-asd} highlights the sensitivity of each scheduling policy to prediction quality, it does not directly compare the absolute performance achieved by different policies. Table \ref{tab:best_policy_results} provides this perspective, comparing absolute performance for the User, Actual, and best-prediction configurations. 
The table confirms that, under low load (M-LR and F-LR), differences between policies are small, because jobs experience limited contention and start shortly after submission. Under high-load, the scheduling policy becomes considerably more consequential. In particular, SJF combined with accurate duration predictions consistently achieves the lowest AWT and ASD. 
In M-HR, the best SJF prediction configuration achieves approximately 44\% lower AWT and 98\% lower ASD than the best EASY-BF configuration. In F-HR, SJF achieves comparable AWT and more than a 77\% reduction in ASD relative to EASY-BF.
These results show that accurate duration predictions are most valuable when a policy can exploit them directly. Therefore, SJF's sensitivity and potential gains make it the most suitable setting for examining how prediction errors affect scheduling.

\paragraph{\textbf{Answer to RQ1.}}

Prediction accuracy does not translate uniformly into scheduling improvements.
Its impact depends on policy design, system load, and workload characteristics.
SJF benefits substantially from accurate predictions, EASY-BF remains largely insensitive, and PRB exhibits intermediate sensitivity.
Differences between predictors are more visible under high-contention, while under low load jobs start almost immediately, leaving little room for the scheduler to exploit duration information.
Lastly, workloads containing many short jobs are particularly vulnerable to harmful ordering mistakes. Overall, standard prediction metrics alone are not reliable proxies for scheduling performance.

\subsection{Impact of Error Characteristics on Scheduling Performance}
\label{sec:results_2}

This section addresses \textbf{RQ2}.  
Since SJF is most sensitive to prediction accuracy, particularly under high contention, we focus on this policy under high load.
Even in this setting, although better predictions generally improve performance, the relationship between accuracy and performance is neither linear nor monotonic. 

We first examine correlations between aggregate prediction and scheduling metrics, then analyze the first hour of M-HR, where differences between predictors are most pronounced. Similar trends occur in F-HR and are omitted for brevity.

\paragraph{\textbf{SJF Under High Load.}}

\begin{table}[!htbp]
    \fontsize{6}{7}\selectfont
    \centering
    \renewcommand{\arraystretch}{1.4}
    
    \begin{subtable}{0.9\columnwidth}
        \centering
        \begin{tabular}{|w{c}{1.4cm}|*4{w{c}{0.7cm}|}}
            \hline
            \multirow{2}{*}{\makecell{\textbf{Scheduling} \\ \textbf{Metric}}} & \multicolumn{4}{c|}{\textbf{Accuracy Metric}} \\ \cline{2-5} 
             & \textbf{MAE} & \textbf{MAPE} & \textbf{EA} & \textbf{TAU} \\ \hline
            \textbf{AWT} & 0.88 & 0.85 & -0.84 & -0.95 \\ \hline
            \textbf{ASD} & 0.93 & 0.92 & -0.81 & -0.97 \\ \hline
        \end{tabular}
        \caption{M-HR scenario.}
        \label{subtab:correlation_m_hr} 
    \end{subtable}
    \hfill 
    \begin{subtable}{0.9\columnwidth}
        \centering
        \begin{tabular}{|w{c}{1.4cm}|*4{w{c}{0.7cm}|}}
            \hline
            \multirow{2}{*}{\makecell{\textbf{Scheduling} \\ \textbf{Metric}}} & \multicolumn{4}{c|}{\textbf{Accuracy Metric}} \\ \cline{2-5} 
             & \textbf{MAE} & \textbf{MAPE} & \textbf{EA} & \textbf{TAU} \\ \hline
            \textbf{AWT} & 0.07 & -0.15 & -0.38 & -0.55 \\ \hline
            \textbf{ASD} & 0.54 & 0.49 & -0.82 & -0.87 \\ \hline
        \end{tabular}
        \caption{F-HR scenario.}
        \label{subtab:correlation_f_hr} 
    \end{subtable}

    \vspace*{1mm}
    \caption{Correlation between traditional prediction metrics and scheduling metrics across predictors for SJF under high-load scenarios.}
    \label{tab:correlation_combined}
\end{table}

\begin{figure*}
    \centering
    \includegraphics[width=1.0\linewidth]{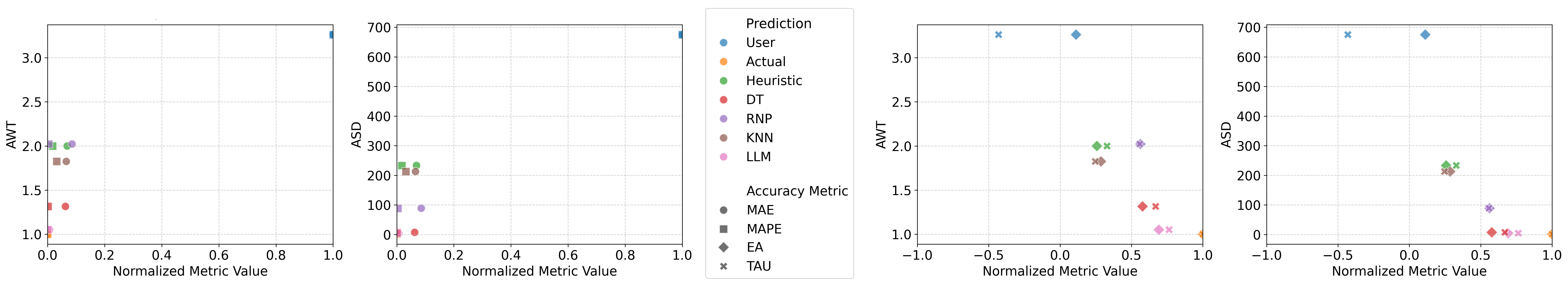}
    \caption{Scheduling metrics vs accuracy metrics for SJF in the M-HR scenario.}
    \label{fig:figure_3}
\end{figure*}

Table~\ref{tab:correlation_combined} reports correlations across the predictors (User, Actual, Heuristic, DT, RNP, KNN and LLM), relating the metric value produced by each predictor to the corresponding scheduling outcomes.
In the M-HR scenario (Table~\ref{subtab:correlation_m_hr}), strong correlations can be observed overall: lower MAE and MAPE are associated with lower AWT and ASD, while higher EA and Kendall’s $\tau$ correlate with better scheduling outcomes. 
However, these aggregate correlations do not fully explain the results in Figure~\ref{fig:figure_3}, where each metric is normalized by its maximum observed value across predictors, yielding values in [0,1] for MAE, MAPE, and EA, and [-1,1] for Kendall's $\tau$. 
Predictors with similar accuracy can lead to substantially different scheduling performance: DT and KNN have similar MAE but different AWT and ASD; similarly, DT and RNP have comparable EA but markedly different scheduling outcomes; moreover, Heuristic achieves a higher $\tau$ than KNN, yet performs worse in scheduling.

In the F-HR scenario (Table~\ref{subtab:correlation_f_hr}), the correlation is substantially weaker, particularly for AWT, which has near-zero correlation with MAE and MAPE. Correlations with ASD remain stronger for EA and Kendall's $\tau$, but the overall mismatch is even more pronounced. For example, User achieves the third-best AWT despite being the worst predictor according to nearly all traditional accuracy metrics, whereas RNP produces the worst scheduling performance despite its mid-tier accuracy.
The root cause likely lies in the fundamental difference between prediction evaluation and scheduling objectives. Metrics such as MAE, MAPE, EA, and $\tau$ measure global error or global ranking consistency, whereas SJF operates as a local ranking mechanism depending only on the relative ordering of the jobs currently waiting in the queue.
This suggests that scheduling performance is primarily affected by local ordering errors, i.e., pairwise inversions between jobs competing at the same time -- a hypothesis we examine directly in the following case study. A model may achieve low average error while still disordering critical job pairs, leading to significant performance degradation, whereas a model with higher absolute errors may preserve the relative ordering of jobs, resulting in better scheduling outcomes.

\paragraph{\textbf{Analysis of the M-HR Scenario.}}

\begin{figure}
    \centering
    \includegraphics[width=1.0\linewidth]{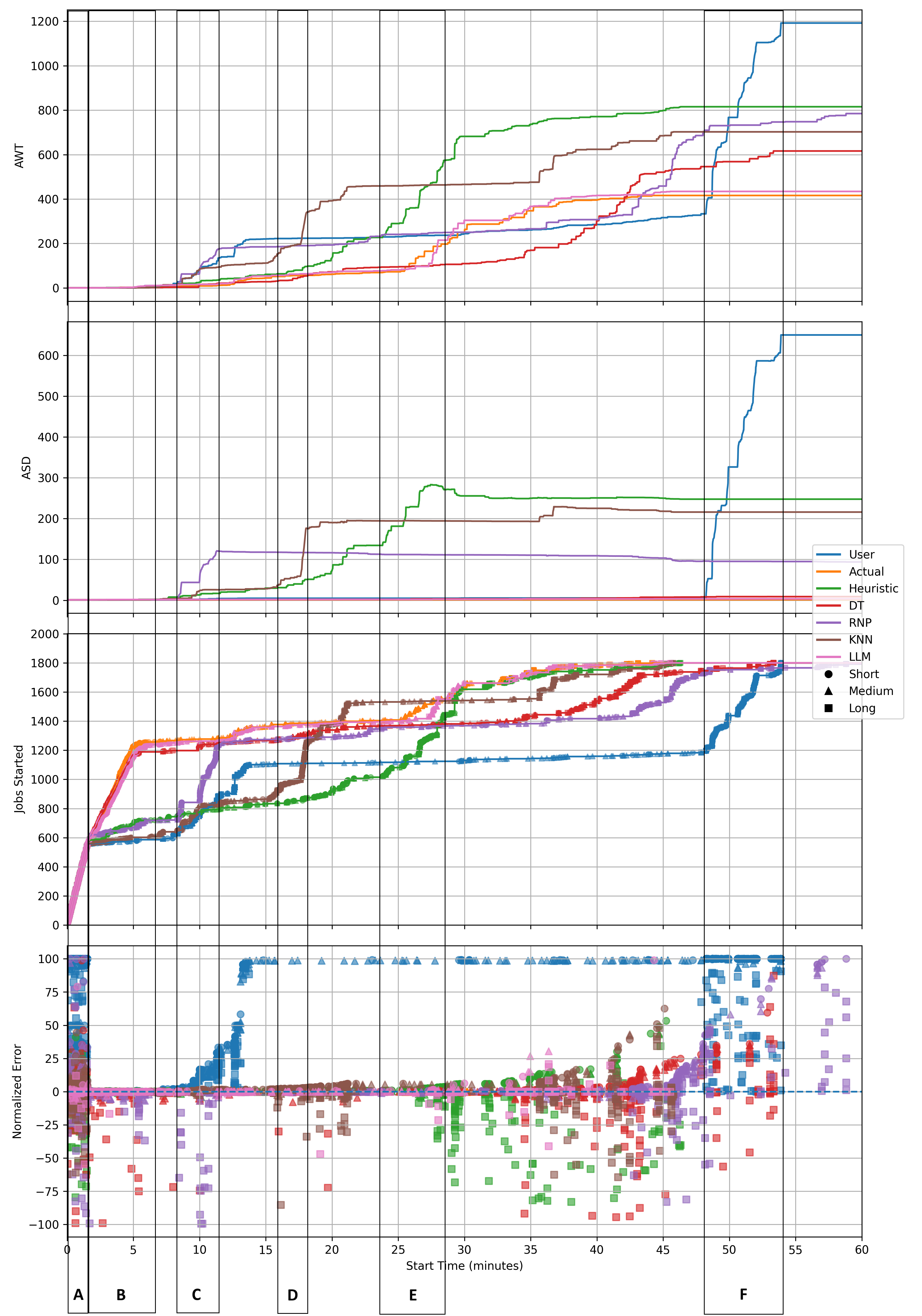}
    \caption{Effects of prediction error on job order and scheduling metrics on a single M-HR workload.}
    \label{fig:figure_4}
\end{figure}

\begin{figure}
    \centering
    \includegraphics[width=1.0\linewidth]{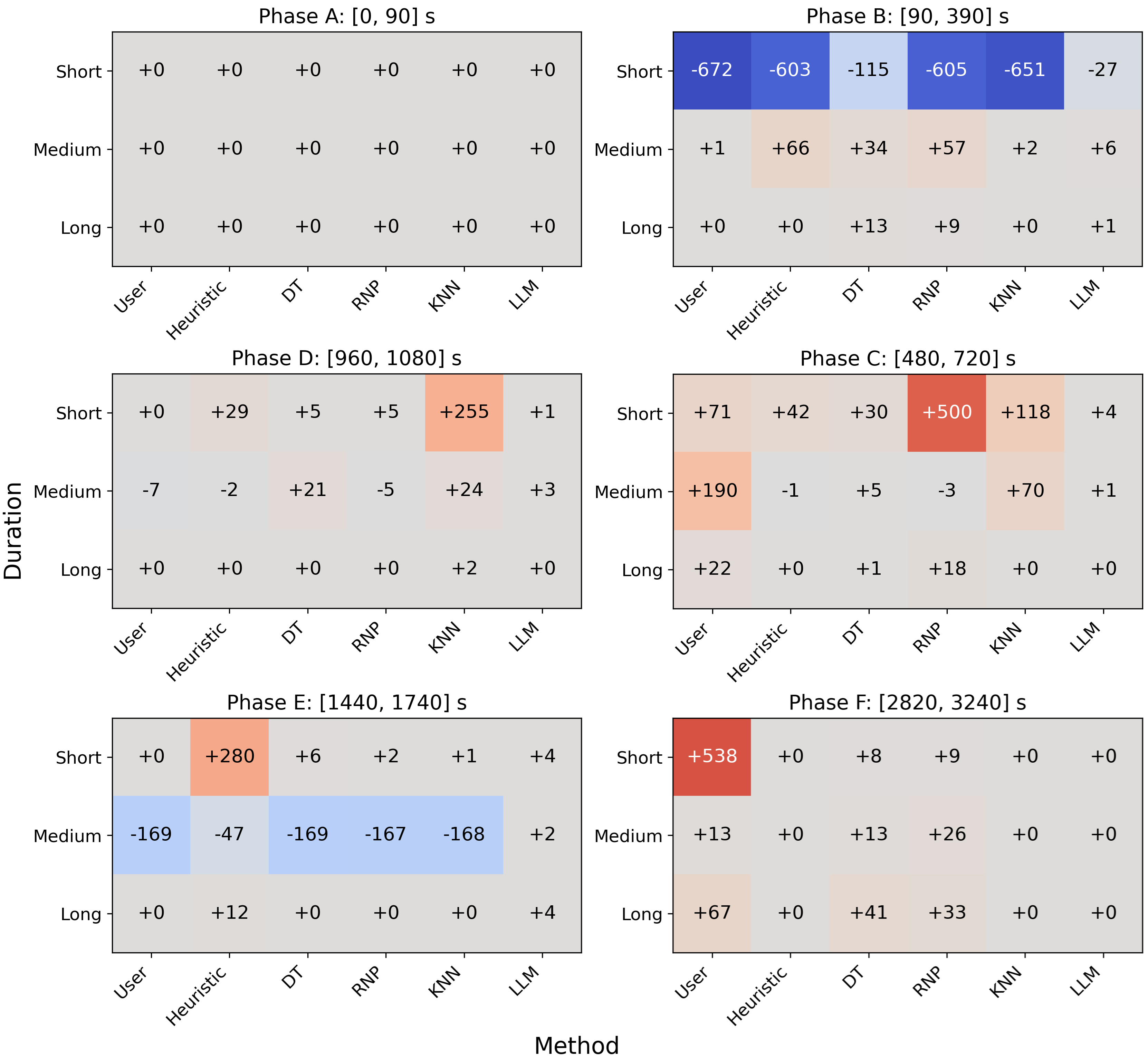}
    \caption{Job count per duration class ($\Delta$ to Actual) in each phase of the considered time window.}
    \label{fig:figure_5}
\end{figure}

\begin{figure}
    \centering
    \includegraphics[width=1.0\linewidth]{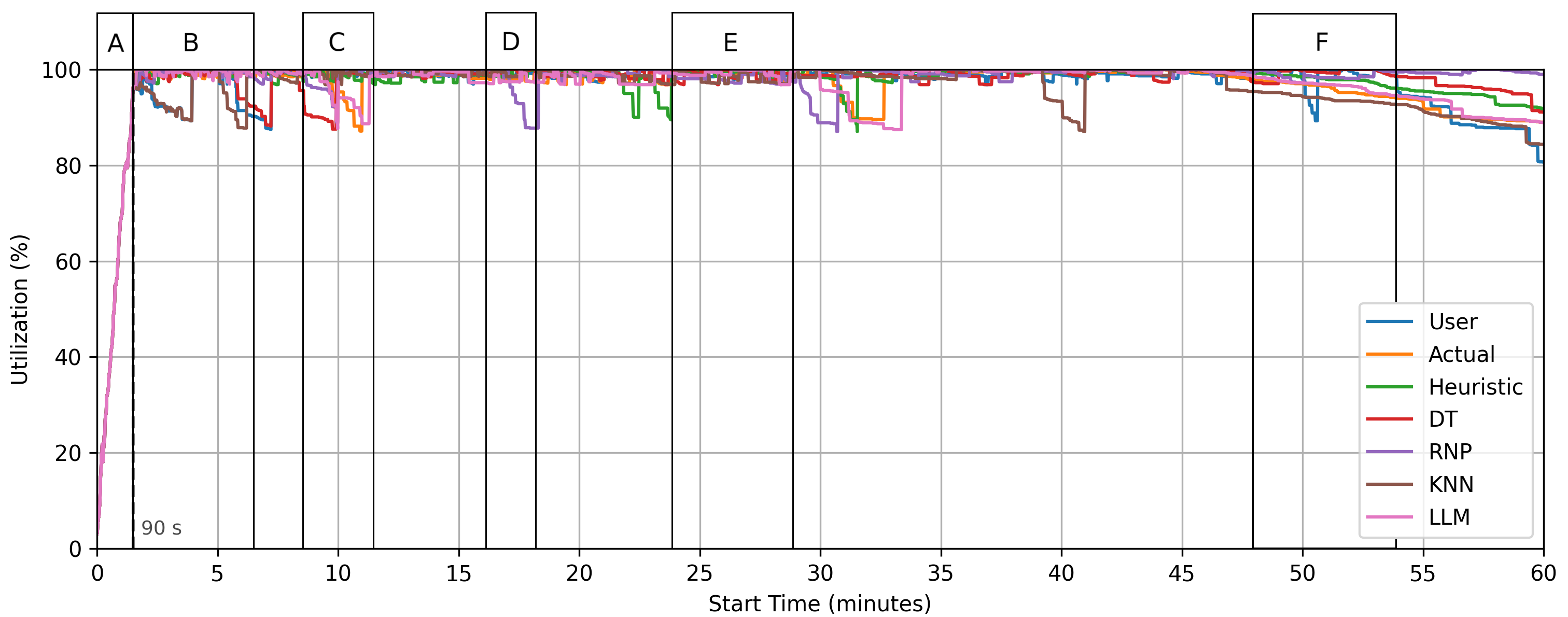}
    \caption{System utilization in the considered time window.}
    \label{fig:figure_6}
\end{figure}

To better understand these dynamics, Figure~\ref{fig:figure_4} provides a detailed visualization of the first hour of simulation of one M-HR workload, showing for each prediction method:
(i) AWT evolution, (ii) ASD evolution, (iii) cumulative number of jobs started and (iv) normalized prediction errors over time. 
Errors are normalized by the maximum job duration in the corresponding workload, allowing overestimation and underestimation patterns to be compared across jobs without the visualization being dominated by extremely long jobs.
Marker shapes indicate the duration class of the job (short, medium, long) starting at that time. Across perspectives, six distinct phases (A–F) can be identified, helping to characterize the simulation's evolution.
To support our analysis, Figure~\ref{fig:figure_5} reports the deviation in job counts (by duration class) relative to Actual, while Figure~\ref{fig:figure_6} shows system utilization over the same interval.

We observe the following in the figures:

\begin{itemize}
    \item \textbf{Phase A:} The system is not saturated, and all jobs start immediately upon submission. Prediction errors have no impact on scheduling performance.
    \item \textbf{Phase B:} As the system reaches saturation, differences emerge in the number and classes of jobs started. In the simulations that rely on User, Heuristic, RNP, and KNN methods, there is a significant drop in the number of jobs started in this phase, and most of these jobs are short. This phase is critical because these methods also exhibit the worst overall scheduling performance.
    \item \textbf{Phases C-F:} The system remains saturated, and short jobs are increasingly delayed, producing spikes in AWT and ASD, with more delay directly translating into higher scheduling metrics. Each phase is primarily associated with a different method: RNP in C, KNN in D, Heuristic in E, and User in F.
\end{itemize}

\begin{figure}
    \centering
    \includegraphics[width=1.0\linewidth]{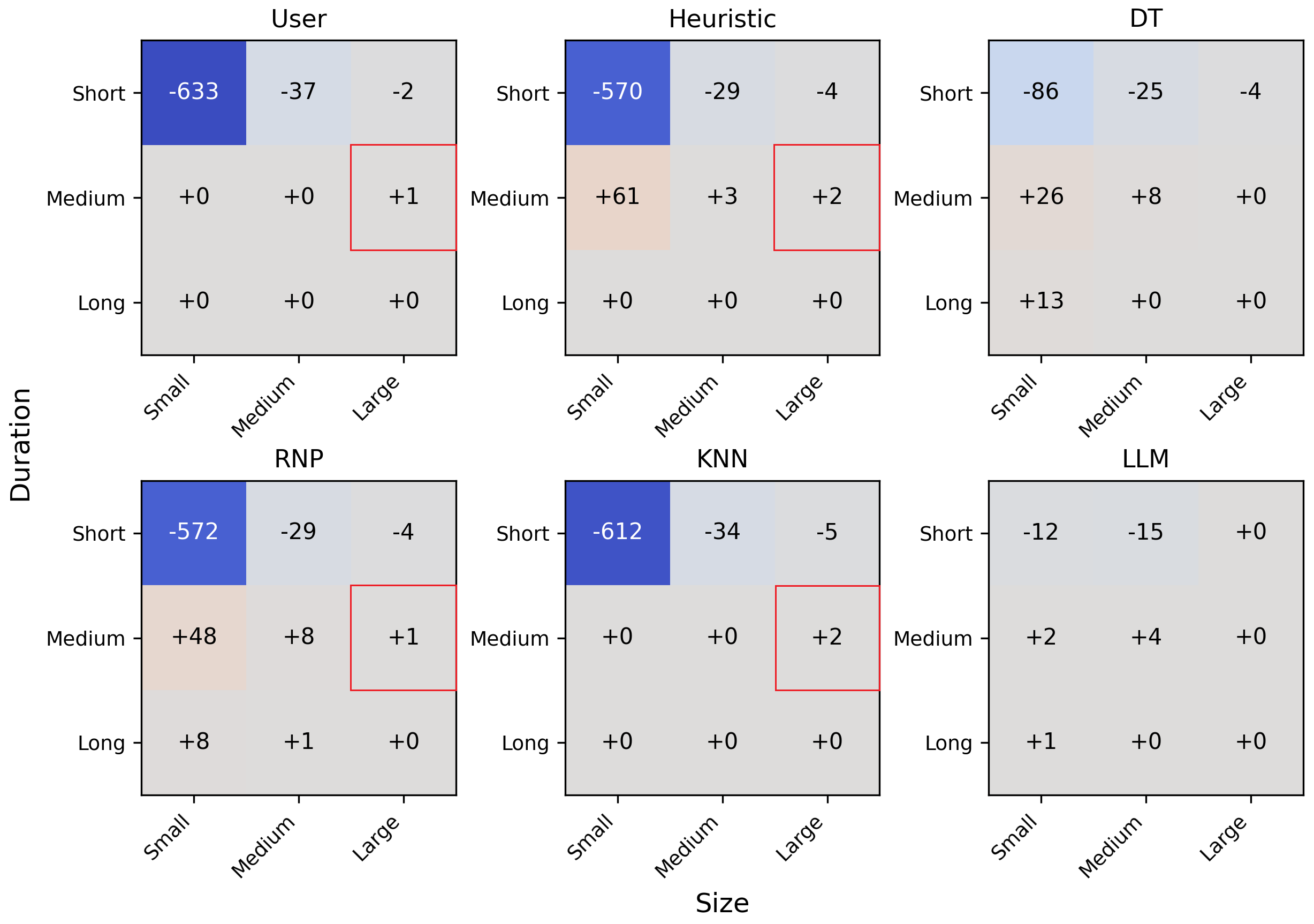}
    \caption{Job count per duration class and size class ($\Delta$ to Actual) in Phase B.}
    \label{fig:figure_7}
\end{figure}

These observations identify delayed execution of short jobs as the immediate cause of increased waiting time and slowdown. 
To explain these delays, we examine Phase B, where predictor behavior first diverges. 
Figure~\ref{fig:figure_7} shows that methods starting fewer short jobs tend to schedule medium-duration, large-size jobs earlier than under actual duration information.
User, Heuristic, RNP, and KNN each start at least one such job during this phase (red squares). 
Although few in number, these jobs occupy substantial resources, preventing the execution of many short jobs.

Table~\ref{tab:critical_jobs} details representative jobs that occupy many nodes and, when scheduled prematurely, block resources otherwise available to short jobs.
A clear example is job \#2699136, which starts 423 seconds early using both User and KNN, but for different reasons. The User estimate is slightly above the actual duration; however, since users tend to overestimate duration by orders of magnitude, this job starts before many shorter jobs whose duration has been extremely overestimated. Conversely, KNN underestimates its duration, directly promoting the job in the queue. 
In both cases, the job occupies 128 nodes prematurely, delaying numerous short jobs.

Other examples show that underestimating medium- or long-duration jobs can also advance their execution, leading to a sharp reduction in system throughput for short jobs and a consequent increase in slowdown. 
In particular, jobs \#2035920 and \#3658813 each occupy 32 nodes for more than ten minutes, creating bottlenecks for short jobs during this phase. 
Interestingly, not all large errors have the same impact. For example, job \#1117457 is heavily underestimated by DT, but starts after Phase B, when most short jobs have already been processed. 
As a result, its impact on scheduling performance is negligible. Similarly, job \# 837369 is massive (128 nodes), but it is submitted later and starts near the end of Phase B under KNN, causing less disruption as the queue has already evolved.

\begin{table}[ht!]
    \centering
    \setlength{\tabcolsep}{3pt}
    \fontsize{6}{7}\selectfont
    \renewcommand{\arraystretch}{1.4}
    \begin{tabular}{cc|r|r|r|r|r|}
        \cline{3-7} 
         &  & \multicolumn{5}{c|}{\textbf{Job ID}} \\
        \cline{3-7} 
         &  & \textbf{2699136} & \textbf{1117457} & \textbf{2035920} & \textbf{3658813} & \textbf{837369} \\
        \hline 
        
        \multicolumn{1}{|c|}{\multirow{4}{*}{\textbf{Job Info}}} 
        & \textbf{Submit time}         &  93  &  113 &  121 &  172 & 260  \\
        \multicolumn{1}{|c|}{} 
        & \textbf{Job duration}             & 328  & 2969 &  643 &  714 & 326  \\
        \multicolumn{1}{|c|}{} 
        & \textbf{Number of nodes}     & 128  &   32 &   32 &   32 & 128  \\
        \multicolumn{1}{|c|}{} 
        & \textbf{Start time}  & 660  & 1725 & 1429 & 1514 & 600  \\
        \hline
        
        \multicolumn{1}{|c|}{\multirow{2}{*}{\textbf{User}}}
        & \textbf{$\Delta$ Duration}     
        & \cellcolor{gray!25}{$+$272} & $+$7831 & $+$85157 & $+$85386 & $+$274 \\
        \multicolumn{1}{|c|}{}
        & \textbf{$\Delta$ Start time}  
        & \cellcolor{gray!25}{$-$423} & $-$1129 & $-$489 & $+$1358 & $+$434 \\
        \hline
        
        \multicolumn{1}{|c|}{\multirow{2}{*}{\textbf{Heuristic}}}
        & \textbf{$\Delta$ Duration}     
        & $+$272 & $-$60 & \cellcolor{gray!25}{$-$300} & \cellcolor{gray!25}{$-$377} & $+$274 \\
        \multicolumn{1}{|c|}{}
        & \textbf{$\Delta$ Start time}  
        & $+$689 & $-$42 & \cellcolor{gray!25}{$-$1078} & \cellcolor{gray!25}{$-$1277} & $+$830 \\
        \hline
        
        \multicolumn{1}{|c|}{\multirow{2}{*}{\textbf{DT}}}
        & \textbf{$\Delta$ Duration}     
        & $-$242 & $-$2767 & $-$125 & $+$793 & $-$1 \\
        \multicolumn{1}{|c|}{}
        & \textbf{$\Delta$ Start time}  
        & $-$64 & $-$1123 & $-$172 & $+$713 & $+$324 \\
        \hline
        
        \multicolumn{1}{|c|}{\multirow{2}{*}{\textbf{RNP}}}
        & \textbf{$\Delta$ Duration}     
        & $+$272 & \cellcolor{gray!25}{$-$2968} & $+$52245 & $-$713 & $+$1 \\
        \multicolumn{1}{|c|}{}
        & \textbf{$\Delta$ Start time}  
        & $+$1184 & \cellcolor{gray!25}{$-$1552} & $+$1713 & $-$1015 & $+$499 \\
        \hline
        
        \multicolumn{1}{|c|}{\multirow{2}{*}{\textbf{KNN}}}
        & \textbf{$\Delta$ Duration}     
        & \cellcolor{gray!25}{$-$235} & $-$2203 & $+$4691 & $+$4558 & \cellcolor{gray!25}{$-$233} \\
        \multicolumn{1}{|c|}{}
        & \textbf{$\Delta$ Start time}  
        & \cellcolor{gray!25}{$-$423} & $-$1137 & $+$665 & $-$205 & \cellcolor{gray!25}{$-$227} \\
        \hline
        
        \multicolumn{1}{|c|}{\multirow{2}{*}{\textbf{LLM}}}
        & \textbf{$\Delta$ Duration}     
        & 0 & 0 & $-$24 & 0 & 0 \\
        \multicolumn{1}{|c|}{}
        & \textbf{$\Delta$ Start time}  
        & $+$18 & 0 & $-$202 & $-$47 & 0 \\
        \hline
        
    \end{tabular}
    \vspace*{1mm}
    \caption{Job scheduling comparison on critical jobs; a gray cell indicates that the job started during Phase B using the corresponding prediction. $\Delta$ Duration is positive for overestimation and negative for underestimation; $\Delta$ Start Time is positive for a late start and negative for an early start.}
     \label{tab:critical_jobs}
\end{table}

The impact of prediction errors is therefore highly context-dependent. An early error involving a critical job can trigger cascading delays, while even large errors may have little effect when the system is under-utilized or their consequences can be absorbed. Scheduling performance is thus governed by local, context-specific ordering errors rather than aggregate prediction accuracy alone.

\paragraph{\textbf{Answer to RQ2.}}
The most harmful prediction errors occur under high contention, altering the local ordering of jobs competing for resources.
In particular, underestimating medium or long jobs that require many nodes, or overestimating short jobs, can cause large jobs to start prematurely and delay numerous short jobs. 
Traditional metrics do not capture how such errors change queue evolution and resource allocation.

This observation motivates the introduction of scheduler-aware metrics that quantify the effects of prediction-driven ordering mistakes while accounting for resource contention, job characteristics, queue composition, and blocking potential, with the goal of better characterizing the observed variations in AWT and ASD.

\section{Scheduler-Aware Metrics}
\label{sec:results_3}

This section addresses \textbf{RQ3} by introducing two scheduler-aware metrics, which are then evaluated in Section~\ref{sec:results_4}. 

As shown in Section~\ref{sec:results_2}, traditional prediction metrics fail to capture the queue-ordering effects that actually drive scheduling performance. Even Kendall's $\tau$ treats all ordering errors equally, although their consequences can differ substantially: delaying a short job behind a large, long-running job under high contention can block a substantial share of resources for an extended period, whereas swapping two jobs of similar size and duration has little effect.

Moreover, scheduling choices affect AWT and ASD differently: ASD is particularly sensitive to short jobs being delayed, whereas AWT is primarily influenced by the amount of queue mass blocked by large and long-running jobs. For this reason, we introduce two complementary ordering damage metrics, OD$_{AWT}$ and OD$_{ASD}$, which combine two components: an \textit{inversion damage} term, which scores individual pairwise ordering errors and is further specialized for AWT and ASD, and a \textit{queue distribution score}, which captures how these errors reshape the overall composition of the queue. These metrics are tailored specifically to the SJF policy, directly aligning with its objective of prioritizing shorter jobs. 

\paragraph{\textbf{Inversion Damage Metric.}}

The first component of both OD metrics measures pairwise ordering errors. Let $Q_t$ denote the set of jobs waiting in the queue at scheduling instant $t$. For every pair of jobs $(i,j)\in Q_t$, let $d_i$, $d_j$ be their actual durations and $\hat d_i$, $\hat d_j$ their predicted durations. Assume that $ d_i < d_j $, so that job $i$ is the shorter job according to the ground truth. A harmful inversion occurs whenever the prediction model incorrectly places the longer job ahead of the shorter one, i.e., $ \hat d_i > \hat d_j$, causing SJF to prioritize the longer job $j$.
For every inversion, a damage weight is assigned based on four factors:
\begin{itemize}
    \item Inversions occurring during highly saturated periods are more likely to affect scheduling performance. Let $U_t$ denote the system utilization at scheduling instant $t$, computed as the fraction of system nodes currently allocated to running jobs.
    \item Larger jobs occupy more resources and therefore have greater blocking potential, which is computed as the ratio between the number of nodes ($n_j$) required by the longer job $j$ and the total number of nodes in the system ($N$).
    \item Long-running jobs can block resources for extended periods. Their influence is captured through a logarithmic duration weight relative to the threshold of short jobs, $thr_s$. 
    The logarithm prevents extremely long jobs from dominating the metric while still assigning progressively larger penalties to inversions involving longer jobs. The inner additive term ensures that the logarithm remains defined for all durations, while the outer additive term guarantees a minimum weight even for very short jobs.
    \item Inversions between jobs with similar durations are less important than inversions between jobs with very different durations. This effect is captured through a normalized duration gap, $\frac{d_j-d_i}{d_j}$.
\end{itemize}

The resulting inversion weight is defined as:

\begin{equation}
    w(i,j,t)
    =
    U_t
    \frac{n_j}{N}
    \left(
    1+\ln\left(1+\frac{d_j}{thr_s}\right)
    \right)
    \frac{d_j-d_i}{d_j}
\label{eq:eq_2}
\end{equation}
The multiplicative form reflects the intuition that all factors must simultaneously contribute for an inversion to become highly damaging, emphasizing inversions involving large, long-running jobs during periods of high utilization, while assigning lower weights to similar-duration jobs and lightly loaded periods.

The resulting Inversion Damage (ID) metric accumulates these weighted inversions throughout queue evolution:

\begin{equation}
    \text{ID}
    =
    \sum_t
    \sum_{(i,j)\in Q_t}
    \mathbbm{1}
    \left(
    \hat d_i > \hat d_j
    \right)
    w(i,j,t)
\label{eq:eq_3}
\end{equation}

where $\mathbbm{1}(\cdot)$ is the indicator function.

\paragraph{\textbf{Queue Distribution Scores.}}

ID captures pairwise inversions but not the overall distribution of jobs within the queue. To account for this, at each scheduling instant, jobs are sorted according to their predicted duration and the queue is partitioned into $B$ equally sized bins, indexed by $b=0, \ldots,B-1$. Let $p_b=\frac{b}{B-1} $ denote the normalized position of bin $b$ within the queue, where $p_b=0$ corresponds to the head of the queue and $p_b=1$ corresponds to the tail. Two Queue-Distribution Scores (QDS$_{AWT}$ QDS$_{ASD}$) are then computed as follows: 

\begin{itemize}
    \item The AWT-oriented score penalizes short and medium jobs near the tail, while assigning a lower penalty to long jobs in that position.
    
        \begin{equation}
            \begin{split}
                \text{QDS}_{AWT}
                &=
                \sum_b
                \left(
                N_{short,b}p_b
                +
                0.5N_{medium,b}p_b
                \right.
                \\
                &\quad
                \left.
                +
                N_{long,b}(1-p_b)
                \right)
            \end{split}
            \label{eq:eq_4}
        \end{equation}
    where $N_{c,b}$ denotes the number of jobs of class $c$ contained in bin $b$. Medium jobs are assigned an intermediate weight of $0.5$ linearly interpolating between short and long jobs.
    \item The ASD-oriented score measures the displacement of short jobs toward the queue tail.

        \begin{equation}
            \text{QDS}_{ASD}
            =
            \sum_b
            N_{short,b}p_b
        \label{eq:eq_5}
        \end{equation}
\end{itemize}

Higher scores indicate queue configurations expected to degrade the corresponding scheduling metric. We use raw counts rather than proportions because the absolute number of affected jobs matters: queues with similar class distributions can have different impacts when their sizes differ.

\paragraph{\textbf{AWT-Oriented Ordering Damage.}}

AWT is particularly affected when prematurely promoted long-running jobs block resources and delay subsequent jobs. We therefore extend ID with two factors: the \textit{blocking horizon} and \textit{queue pressure}.

The blocking horizon estimates how long the promoted job $j$ is likely to interfere with subsequent scheduling decisions. It is conceptually related to the third component of $w(i,j,t)$, however they operate at different scales. The logarithmic duration weight of $w(i,j,t)$ substantially compresses even very large differences in duration, capturing the immediate severity of an inversion, without dominating the metric. In contrast, the blocking horizon models the persistence of the scheduling disruption caused by the inversion. Consequently, for AWT we give extra emphasis to exceptionally long jobs whose effects may persist for extended periods, influencing the waiting time of many subsequent jobs. We define the blocking horizon of job $j$ as:

\begin{equation}
    H_j
    =
    \left(
    \max
    \left(
    \frac{d_j}{\widetilde d},
    1
    \right)
    \right)^\gamma
\label{eq:eq_6}
\end{equation}

where $\widetilde d$ is the workload's median duration, and $\gamma$ is a scaling exponent. 
Using $\gamma<1$ limits the influence of the heavy-tailed duration distribution while retaining greater discrimination among long jobs than a logarithmic transformation.
Jobs at or below the median duration receive a neutral multiplier of $H_j=1$, so only jobs longer than the median have increased weight.

Scheduling congestion is heavily influenced by the overall state of the queue at each scheduling instant $t$. Indeed, inversions occurring during highly congested queue states are expected to have larger impact than identical inversions occurring when few jobs are waiting. We capture this through a snapshot-level queue pressure term:

\begin{equation}
    P_t
    =
    \ln(1+|Q_t|)
    \left(
    1+ \frac{\sum_{k \in Q_t} d_k}{\sum_{k \in W} d_k}
    \right)
\label{eq:eq_7}
\end{equation}

where $|Q_t|$ is the number of waiting jobs, $\sum_{k \in Q_t} d_k$ is 
their total duration, and $\sum_{k \in W} d_k$ is the total duration 
of the entire workload $W$. This term increases with queue length sublinearly (logarithm), while accounting for the proportion of total workload mass currently waiting in the queue.
This reflects the intuition that congestion depends jointly on the number of jobs waiting and the workload they represent.

For AWT, we define the inversion damage as:

\begin{equation}
    \text{ID}_{AWT}
    =
    \sum_t
    \sum_{(i,j)\in Q_t}
    \mathbbm{1}
    \left(
    \hat d_i > \hat d_j
    \right)
    w(i,j,t)
    H_j
    P_t
\label{eq:eq_8}
\end{equation}

Thus, each inversion is amplified by the longer job's blocking horizon and the queue's congestion. Unlike $U_t$, which measures resource occupancy by running jobs, $P_t$ captures the backlog awaiting execution.
Together, the two terms ensure that inversions are weighted most heavily when both resources are scarce and demand for them is high.

Finally, the AWT-oriented OD metric is computed as:

\begin{equation}
    \text{OD}_{AWT}
    =
    \text{ID}_{AWT}
    \left(
    1+\alpha \text{QDS}_{AWT}
    \right)
\label{eq:eq_9}
\end{equation}
where $\alpha$ controls the contribution of queue composition.
The multiplicative formulation treats QDS as an amplification factor while preserving ID$_{AWT}$ as the baseline when QDS$_{AWT}=0$.
This formulation emphasizes inversions capable of delaying large portions of the workload and therefore reflects the mechanisms that primarily drive waiting time.

\paragraph{\textbf{ASD-Oriented Ordering Damage.}}

ASD is particularly sensitive to delays affecting short jobs: the same waiting time produces a larger slowdown for a short job than for a long one.
To capture this effect, we introduce a \emph{slowdown sensitivity factor}:

\begin{equation}
    S_i
    =
    \frac{
    1
    }{
    1+\ln
    \left(
    1+\frac{d_i}{thr_s}
    \right)
    }
\label{eq:eq_10}
\end{equation}
where $i$ refers to the shorter job involved in the inversion. $S_i$ is the reciprocal of the same logarithmic duration term used in $w(i,j,t)$, now applied to the shorter job $i$ rather than the longer job $j$: whereas that term grows with duration to amplify the weight of long jobs, its reciprocal here shrinks with duration, so short jobs (small $d_i$) receive the largest sensitivity weight.

For ASD, we define inversion damage as:

\begin{equation}
    \text{ID}_{ASD}
    =
    \sum_t
    \sum_{(i,j)\in Q_t}
    \mathbbm{1}
    \left(
    \hat d_i > \hat d_j
    \right)
    w(i,j,t)
    S_i
\label{eq:eq_11}
\end{equation}
This represents an inversions' base damage, modulated by its slowdown sensitivity: since $S_i \in (0,1]$ by construction, this term can only reduce or leave unchanged the base damage $w(i,j,t)$.
Consequently, inversions involving very short jobs receive substantially larger penalties than inversions involving medium or long jobs.

Finally, the ordering damage metric for ASD is defined as:

\begin{equation}
    \text{OD}_{ASD}
    =
    \text{ID}_{ASD}
    \left(
    1+\alpha \text{QDS}_{ASD}
    \right)
\label{eq:eq_12}
\end{equation}

where $\alpha$ again controls the contribution of queue composition, as in OD$_{AWT}$. 
This formulation directly reflects the mechanisms responsible for slowdown degradation, namely harmful inversions involving short jobs and queue configurations that systematically postpone their execution.

\section{Evaluation of the Scheduler-Aware Metrics}
\label{sec:results_4}

This section evaluates the scheduler-aware metrics introduced in Section~\ref{sec:results_3}, addressing the remainder of \textbf{RQ3}. In the present study, OD$_{AWT}$ and OD$_{ASD}$ are computed using workload traces generated by the scheduling simulations, enabling direct comparison with AWT and ASD.
Although we use simulation traces in this study, the metrics do not require observed scheduling outcomes: $Q_t$ and $U_t$ can be derived from a workload trace and job duration predictions, allowing evaluation without running a scheduling simulation.

In the experiments, we set $\gamma=0.75$ and $\alpha=1.0$ after an initial parameter exploration, and focus on a single workload in each M-HR and F-HR scenario.
Table \ref{tab:correlation_sched_aware_combined} shows that the proposed metrics achieve substantially stronger correlations with scheduling performance than all traditional prediction metrics considered in this work, in both M-HR and F-HR scenarios.

\begin{table}[!htbp]
    \fontsize{6}{7}\selectfont
    \setlength{\tabcolsep}{4pt}
    \centering
    \renewcommand{\arraystretch}{1.4}
    
    \begin{subtable}{\columnwidth}
        \centering
        \begin{tabular}{|c|c|c|c|c|c|c|}
            \hline
            \multirow{2}{*}{\makecell{\textbf{Scheduling} \\ \textbf{Metric}}} & \multicolumn{4}{c|}{\textbf{Accuracy}} & \multicolumn{2}{c|}{\textbf{Ordering Damage}} \\ \cline{2-7} 
             & \textbf{MAE} & \textbf{MAPE} & \textbf{EA} & \textbf{TAU} & \textbf{OD$_{AWT}$} & \textbf{OD$_{ASD}$} \\ \hline
            \textbf{AWT} & 0.88 & 0.85 & -0.84 & -0.95 & 0.99 & N/A \\ \hline
            \textbf{ASD} & 0.93 & 0.92 & -0.81 & -0.97 & N/A  & 0.99 \\ \hline
        \end{tabular}
        \caption{Single M-HR workload.}
        \label{subtab:correlation_sched_aware_m_hr} 
    \end{subtable}
    
    \vspace*{1mm}
    \begin{subtable}{\columnwidth}
        \centering
        \begin{tabular}{|c|c|c|c|c|c|c|}
            \hline
            \multirow{2}{*}{\makecell{\textbf{Scheduling} \\ \textbf{Metric}}} & \multicolumn{4}{c|}{\textbf{Accuracy}} & \multicolumn{2}{c|}{\textbf{Ordering Damage}} \\ \cline{2-7} 
             & \textbf{MAE} & \textbf{MAPE} & \textbf{EA} & \textbf{TAU} & \textbf{OD$_{AWT}$} & \textbf{OD$_{ASD}$} \\ \hline
            \textbf{AWT} & 0.07 & -0.15 & -0.38 & -0.55 & 0.96 & N/A \\ \hline
            \textbf{ASD} & 0.54 & 0.49 & -0.82 & -0.87 & N/A & 0.92  \\ \hline
        \end{tabular}
        \caption{Single F-HR workload.}
        \label{subtab:correlation_sched_aware_f_hr} 
    \end{subtable}

    \vspace*{1mm}
    \caption{Correlation between scheduling metrics and traditional prediction and ordering damage metrics (across predictors for SJF on two high-load workloads).
    }
    \label{tab:correlation_sched_aware_combined}
\end{table}

\begin{figure}
    \centering
    \includegraphics[width=1.0\linewidth]{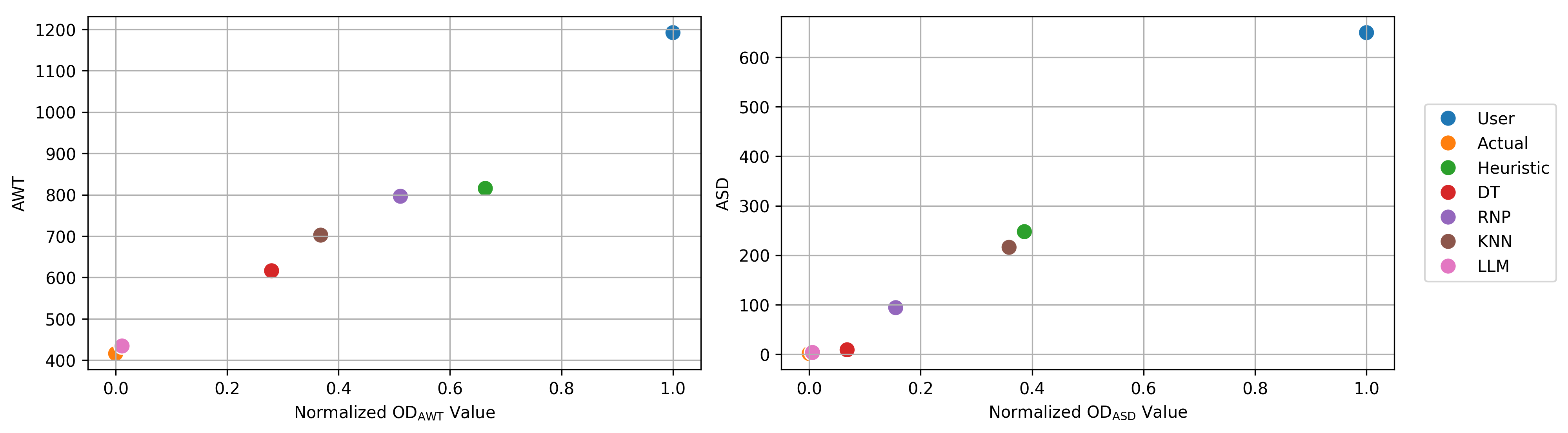}
    \caption{Scheduling metrics versus ordering damage metrics for SJF on a single M-HR workload.}
    \label{fig:figure_8}
\end{figure}

Figure \ref{fig:figure_8} shows the relationship between the new metrics and scheduling metrics on a single M-HR workload. 
Predictors form a clear progression from Actual and LLM, which exhibit low ordering damage and better scheduling outcomes, to User and Heuristic, which exhibit higher damage and worse outcomes. 
Unlike the traditional metrics in Figure~\ref{fig:figure_3}, the proposed metrics clearly separate predictors with different scheduling performance, following an approximately linear trend. 
This suggests that the proposed metrics not only preserve the ranking of prediction methods but also provide a meaningful estimate of the magnitude of the resulting scheduling impact. 
Notably, Actual, which by construction introduces no prediction error, registers near-zero ordering damage in both panels, confirming that the metrics correctly vanish in the absence of prediction errors.

\paragraph{\textbf{Ablation Study.}}

The evaluated variants include: (i) ID (inversion damage), (ii) ID$_H$ (ID + blocking horizon), (iii) ID$_P$ (ID + queue pressure), (iv) ID$_{AWT}$ (ID + blocking horizon + queue pressure), (v) ID$_{ASD}$ (ID + slowdown sensitivity), (vi) OD$^{base}_{AWT}$ (ID + QDS$_{AWT}$), (vii) OD$^{base}_{ASD}$ (ID + QDS$_{ASD}$), (viii) OD$_{AWT}$ (complete formulation) and (ix) OD$_{ASD}$ (complete formulation). 

\begin{table}[htbp]
    \centering
    \setlength{\tabcolsep}{5pt}
    \fontsize{6}{7}\selectfont
    \renewcommand{\arraystretch}{1.4}
    \begin{tabular}{|l|c|c|c|c|}
        \hline
        \multirow{2}{*}{\makecell{\textbf{Metric}}} & \multicolumn{2}{c|}{\textbf{M-HR}} & \multicolumn{2}{c|}{\textbf{F-HR}} \\ \cline{2-5}
         & \textbf{AWT} & \textbf{ASD} & \textbf{AWT} & \textbf{ASD} \\ \hline
        ID & 0.942 & 0.919 & 0.887 & 0.740 \\ \hline
        ID$_H$ & 0.735 & N/A & 0.910 & N/A \\ \hline
        ID$_P$ & 0.932 & N/A & 0.894 & N/A \\ \hline
        ID$_{AWT}$ & 0.785 & N/A & 0.919 & N/A \\ \hline
        OD$^{base}_{AWT}$ & 0.943 & N/A & 0.933 & N/A \\ \hline
        OD$_{AWT}$ & \textbf{0.988} & N/A & \textbf{0.958} & N/A \\ \hline
        ID$_{ASD}$ & N/A & 0.954 & N/A & 0.867 \\ \hline
        OD$^{base}_{ASD}$ & N/A & 0.990 & N/A & 0.902 \\ \hline
        OD$_{ASD}$ & N/A & \textbf{0.993} & N/A & \textbf{0.920} \\ \hline
    \end{tabular}
    \caption{Ablation of the ordering damage metrics on two high-load workloads across predictors.}
    \label{tab:ablation_study}
\end{table}

Table \ref{tab:ablation_study} reports the resulting correlation with AWT and ASD for the M-HR and F-HR scenarios. Each correlation is computed across the predictors, allowing us to evaluate how well each ablated formulation captures the variation in scheduling performance induced by different predictors. Several observations emerge from the ablation study. 

First, the base inversion metric ID already exhibits high correlations with scheduling metrics in both workloads, confirming the importance of pairwise ordering errors on critical jobs. 

Second, the individual weighting terms do not consistently improve performance when considered in isolation. 
In particular, individual AWT weighting terms produce mixed results: ID$_H$ and ID$_P$ do not consistently improve correlation, and combining them improves AWT correlation in F-HR but reduces it in M-HR. 
By contrast, ID$_{ASD}$ consistently improves correlation with ASD, supporting the importance of explicitly weighting inversions involving short jobs.

A different picture emerges when queue-distribution information is introduced. 
The base OD variants achieve correlations comparable to or higher than ID, indicating that queue composition captures information not represented by inversion counts alone.
Most importantly, the complete formulations OD$_{AWT}$ and OD$_{ASD}$, which additionally incorporate queue-distribution information into ID$_{AWT}$ and ID$_{ASD}$ through the corresponding QDS terms, achieve the strongest correlation in all cases. For AWT, OD$_{AWT}$ improves the correlation from 0.942 to 0.988 on M-HR and from 0.887 to 0.958 on F-HR. Similarly, for ASD, OD$_{ASD}$ improves the correlation from 0.919 to 0.993 on M-HR and from 0.740 to 0.920 on F-HR. 

Taken together, these results indicate that accurately characterizing scheduling performance requires accounting for contention, blocking potential, and the overall distribution of jobs throughout the queue. The consistent improvements achieved by the complete formulations therefore provide empirical support for the inclusion of all components of the proposed metrics.

\paragraph{\textbf{Statistical Significance.}}

To assess consistency across workloads, we independently compute correlations for each metric across the five M-HR and five F-HR workloads. 
Table \ref{tab:statistical_significance} reports the mean and standard deviation.
We use the paired Wilcoxon signed-rank test~\cite{wilcoxon1945individual} and report absolute correlations to account for metrics whose directions differ.

For AWT, OD$_{AWT}$ achieved the highest average correlation with AWT ($0.971 \pm 0.041$), substantially exceeding all traditional prediction metrics. The improvements over MAE, MAPE, EA, and TAU were all statistically significant ($p \leq 0.006$), indicating that the observed gains are consistent across workloads rather than being driven by a small number of favorable cases. 
Similarly, for ASD, OD$_{ASD}$ achieved the highest average correlation ($0.929 \pm 0.056$). The improvements over MAE and MAPE were again statistically significant ($p=0.001$ in both cases). Although OD$_{ASD}$ also exhibited higher average correlations than EA and TAU, these differences were not statistically significant ($p=0.188$ and $p=0.203$, respectively). 
This is consistent with the strong relationship between rank-based metrics and slowdown observed in Section~\ref{sec:results_2}.
However, the analysis in Figure \ref{fig:figure_3} also showed that correlation alone is not sufficient to characterize scheduling relevance: predictors with similar metric values can still produce substantially different scheduling outcomes, indicating that global ranking agreement does not fully capture the local queue interactions that drive scheduling performance.
Unlike TAU, however, OD$_{ASD}$  explicitly incorporates scheduler-specific mechanisms such as queue contention and inversion severity, offering a more interpretable and generalizable explanation of slowdown degradation. 

Overall, the statistical analysis confirms that the proposed scheduler-aware metrics consistently provide stronger explanations of scheduling performance than traditional prediction metrics, particularly when compared with error-based measures such as MAE and MAPE.

\begin{table}[!htbp]
    \fontsize{6}{7}\selectfont
    \centering
    \renewcommand{\arraystretch}{1.4}
    \begin{tabular}{|l|l|c|c|}
        \cline{2-4}
        \multicolumn{1}{l|}{} & \textbf{Metric} & \textbf{AWT} & \textbf{ASD} \\ \hline
        \multirow{4}{*}{\textbf{Accuracy}} 
        & \textbf{MAE} & $0.757 \pm 0.087$ & $0.682 \pm 0.124$ \\ \cline{2-4}
        & \textbf{MAPE} & $0.271 \pm 0.193$ & $0.621 \pm 0.165$ \\ \cline{2-4}
        & \textbf{EA} & $0.804 \pm 0.163$ & $0.900 \pm 0.104$ \\ \cline{2-4}
        & \textbf{TAU} & $0.807 \pm 0.118$ & $0.911 \pm 0.076$ \\ \hline
        \multirow{2}{*}{\textbf{Ordering Damage}} 
        & \textbf{OD$_{AWT}$} & $\mathbf{0.971} \pm 0.041$ & N/A \\ \cline{2-4}
        & \textbf{OD$_{ASD}$} & N/A & $\mathbf{0.929} \pm 0.056$ \\ \hline
    \end{tabular}
    \caption{Average correlation of scheduling metrics with accuracy and ordering damage metrics, across predictors, for SJF on 10 high-load workloads.}
    \label{tab:statistical_significance}
\end{table}

\paragraph{\textbf{Answer to RQ3.}}
The proposed ordering damage metrics characterize prediction quality by explicitly quantifying how prediction errors distort queue ordering. 
They incorporate job duration, resource requirements, blocking potential, queue pressure, and queue composition. The ablation study shows that each component contributes to capturing different aspects of scheduling degradation, while the complete formulations achieve the strongest correlations with both AWT and ASD. Furthermore, statistical significance tests demonstrate that these improvements are consistent across workloads and significantly outperform widely used error-based metrics such as MAE and MAPE. Consequently, the proposed metrics narrow the gap between prediction-level accuracy and system-level effectiveness.

\section{Conclusions}\label{sec:conc}

Job duration prediction is an important component of HPC scheduling, but improvements in prediction accuracy do not necessarily translate into better scheduling performance. 
This work addresses this gap by using a simulation-based evaluation framework that integrates multiple predictors into common scheduling policies and evaluates their impact across workload and load scenarios. 
Although more accurate predictors generally improve scheduling outcomes, the relationship is highly dependent on scheduler design, system load, and the specific errors produced by the predictor.

Two findings clarify when prediction quality matters. 
First, its practical value depends on system load: under low-load,
jobs start with little delay and prediction errors have limited impact; as the system approaches saturation, these errors increasingly affect queue evolution and scheduling metrics.
Second, sensitivity to prediction quality varies across scheduling policies. SJF can benefit substantially from accurate predictions but is also highly vulnerable to errors, whereas EASY-BF remains comparatively robust because its backfilling mechanism limits the influence of duration estimates on job priority.

Our analysis further shows that scheduling degradation is driven primarily by local queue-level effects rather than by aggregate prediction accuracy. 
In particular, harmful ordering inversions among competing jobs during resource contention can delay short jobs and trigger cascading increases in waiting time and slowdown.
Their impact depends on when errors occur, the duration and resource requirements of affected jobs, and the composition of the queue.
Consequently, even large prediction errors may have little effect outside critical periods, while smaller errors can be disruptive when they alter job ordering under saturation.

Based on these observations, we introduced two scheduler-aware metrics, OD$_{AWT}$ and OD$_{ASD}$, which quantify the scheduling impact of prediction errors by accounting for for queue ordering, system utilization, job size, job duration, and queue composition. 
Across the evaluated workloads, they exhibit stronger correlations with AWT and ASD than traditional prediction metrics, 
with improvements found to be statistically significant.
The ablation study also shows that their components capture complementary aspects of scheduling degradation.

Importantly, these metrics are not intended to replace scheduling metrics: AWT and ASD remain the definitive measures of scheduler performance when simulation or production outcomes are available.
Instead, OD$_{AWT}$ and OD$_{ASD}$ help explain why a predictor performs well or poorly from a scheduling perspective and provide scheduler-aware objectives for comparing prediction models before extensive simulation campaigns.

More broadly, this work highlights a challenge shared by many decision-making systems: improved predictive accuracy does not guarantee proportional operational gains.
Our results suggest that evaluation methodologies should move beyond accuracy-only objectives and account for the downstream consequences of prediction errors.

Several directions emerge for future research. First, the proposed metrics should be validated on workload traces from additional production HPC systems, to assess their generality across varying workload characteristics and resource configurations. 
Second, the methodology could be extended to other scheduling policies.
In SJF, prediction errors primarily affect queue ordering, whereas other policies may be more sensitive to reservation violations, lost backfill opportunities, or increased resource fragmentation. Consequently, the proposed framework should be viewed as a general approach to constructing scheduler-aware prediction metrics rather than as a formulation specific to SJF.
Third, these metrics could be integrated directly into model training. 
Rather than minimizing generic prediction losses such as MAE or MAPE, future models could optimize scheduler-aware objectives directly through decision-focused learning \cite{mandi2024decision}, reinforcement learning, or other feedback-driven approaches. In the HPC context, historical scheduling outcomes could guide models toward strategies that improve downstream performance rather than prediction accuracy alone.
Lastly, future work could investigate the interaction between scheduling outcomes and workload generation. This study assumes that job submission times are independent of scheduling decisions, whereas users in production systems may adapt their submission behavior to observed performance. Madon et al.~\cite{madon2024replay} address this feedback through the ``Replay with Feedback" simulation approach. Extending our methodology to incorporate such effects would allow us to study not only how prediction errors influence scheduling, but also how the resulting system behavior shapes future job arrivals.

\section{Declaration of generative AI and AI-assisted technologies in the manuscript preparation process}
During the preparation of this work, the authors used various tools (ChatGPT, Claude, Gemini) to enhance the clarity, phrasing, and overall stylistic flow of the text. After using these tools, the authors reviewed and edited the content as needed and take full responsibility for the content of the published article.

\section{Acknowledgments} 
This research was partly supported by the EuroHPC JU-RIA SEANERGYS project (g.a. 101177590).

\printcredits

\bibliographystyle{model1-num-names}

\bibliography{4_references}

@inproceedings{kyaw2020review,
    author={Kyaw, Lett Yi and Phyu, Sabai},
    booktitle={2020 IEEE Conference on Computer Applications(ICCA)}, 
    title={Scheduling Methods in HPC System: Review}, 
    year={2020},
    volume={},
    number={},
    pages={1-6},
    doi={10.1109/ICCA49400.2020.9022849}
}

@InProceedings{baileylee2005users,
    author="Bailey Lee, Cynthia
    and Schwartzman, Yael
    and Hardy, Jennifer
    and Snavely, Allan",
    editor="Feitelson, Dror G.
    and Rudolph, Larry
    and Schwiegelshohn, Uwe",
    title="Are User Runtime Estimates Inherently Inaccurate?",
    booktitle="Job Scheduling Strategies for Parallel Processing",
    year="2005",
    publisher="Springer Berlin Heidelberg",
    address="Berlin, Heidelberg",
    pages="253--263",
    isbn="978-3-540-31795-1"
}

@INPROCEEDINGS {romerougalde2026evaluating,
    author = { Romero-Ugalde, Hector and Faqir-Rhazoui, Youssef and Funk, Marlon and Cruz, Jesus Gorronogoitia },
    booktitle = { 2026 IEEE/SBC 38th International Symposium on Computer Architecture and High Performance Computing (SBAC-PAD) },
    title = {{ Evaluating Runtime Prediction and Conservative Walltime Policies in HPC Systems }},
    year = {2026},
    volume = {},
    ISSN = {},
    pages = {377-385},
    doi = {10.1109/SBAC-PAD70266.2026.00044},
    publisher = {IEEE Computer Society},
    address = {Los Alamitos, CA, USA},
    month = Oct
}

@inproceedings{antici2023pm100,
    author = {Antici, Francesco and Seyedkazemi Ardebili, Mohsen and Bartolini, Andrea and Kiziltan, Zeynep},
    title = {PM100: A Job Power Consumption Dataset of a Large-scale Production HPC System},
    year = {2023},
    isbn = {9798400707858},
    publisher = {Association for Computing Machinery},
    address = {New York, NY, USA},
    doi = {10.1145/3624062.3624263},
    booktitle = {Proceedings of the SC '23 Workshops of the International Conference on High Performance Computing, Network, Storage, and Analysis},
    pages = {1812–1819},
    numpages = {8},
    location = {Denver, CO, USA},
    series = {SC-W '23}
}

@article{antici2025fdata,
    author       = {Francesco Antici and Andrea Bartolini and Jens Domke and Zeynep Kiziltan and Keiji Yamamoto},
    title        = {F-DATA: A Fugaku Workload Dataset for Job-centric Predictive Modelling in HPC Systems},
    journal      = {Scientific Data},
    year         = {2025},
    volume        = {12},
    number        = {1},
    pages         = {1321},
    doi           = {10.1038/s41597-025-05633-1},
    issn          = {2052-4463},
    month         = jul,
    day           = {30}
}

@article{galleguillos2019accasim,
    author    = {Cristian Galleguillos and Zeynep Kiziltan and Alessio Netti and Ricardo Soto},
    title     = {AccaSim: a customizable workload management simulator for job dispatching research in HPC systems},
    journal   = {Cluster Computing},
    year      = {2020},
    volume    = {23},
    number    = {1},
    pages      = {107--122},
    doi       = {10.1007/s10586-019-02905-5},
    issn      = {1573-7543},
    month     = mar
}

@article{tsafrir2007backfilling,
    title={Backfilling using system-generated predictions rather than user runtime estimates},
    author={Tsafrir, Dan and Etsion, Yoav and Feitelson, Dror G},
    journal={IEEE Transactions on Parallel and Distributed Systems},
    volume={18},
    number={6},
    pages={789--803},
    year={2007},
    publisher={IEEE}
}

@inproceedings{gaussier2015improving,
    title={Improving backfilling by using machine learning to predict running times},
    author={Gaussier, Eric and Glesser, David and Reis, Valentin and Trystram, Denis},
    booktitle={Proceedings of the International Conference for High Performance Computing, Networking, Storage and Analysis},
    pages={1--10},
    year={2015}
}

@article{park2017runtime,
    title={Runtime prediction of parallel applications with workload-aware clustering},
    author={Park, Ju-Won and Kim, Eunhye},
    journal={The Journal of Supercomputing},
    volume={73},
    number={11},
    pages={4635--4651},
    year={2017},
    publisher={Springer}
}

@inproceedings{chen2020runtime,
    title={Runtime prediction of high-performance computing jobs based on ensemble learning},
    author={Chen, Xiaomeng and Zhang, Hui and Bai, Hanli and Yang, Chunming and Zhao, Xujian and Li, Bo},
    booktitle={Proceedings of the 2020 4th International Conference on High Performance Compilation, Computing and Communications},
    pages={56--62},
    year={2020}
}

@inproceedings{naghshnejad2018adaptive,
    title={Adaptive online runtime prediction to improve HPC applications latency in cloud},
    author={Naghshnejad, Mina and Singhal, Mukesh},
    booktitle={2018 IEEE 11th International Conference on Cloud Computing (CLOUD)},
    pages={762--769},
    year={2018},
    organization={IEEE}
}

@inproceedings{wang2019novel,
    title={A novel two-step job runtime estimation method based on input parameters in HPC system},
    author={Wang, Qiqi and Li, Jing and Wang, Shuo and Wu, Guibao},
    booktitle={2019 IEEE 4th International Conference on Cloud Computing and Big Data Analysis (ICCCBDA)},
    pages={311--316},
    year={2019},
    organization={IEEE}
}

@inproceedings{liu2025ora,
    title={ORA: Job Runtime Prediction for High-Performance Computing Platforms Using the Online Retrieval-Augmented Language Model},
    author={Liu, Hongyi and Ma, Yinping and Huang, Xiaosong and Zhang, Lingzhe and Jia, Tong and Li, Ying},
    booktitle={Proceedings of the 39th ACM International Conference on Supercomputing},
    pages={884--894},
    year={2025}
}

@inproceedings{lehai2025hdem,
    title={HDEM: A Hierarchical Dynamic Ensemble Model for Accurate Runtime Prediction on High Performance Computing Systems},
    author={Hai, Thanh Hoang Le and Tuan, Huy Nguyen and Dang, Bao Tran and Thuong, Bao Vo and Dinh, Khoi Phan Tran and Thoai, Nam},
    booktitle={International Conference on Future Data and Security Engineering},
    pages={184--198},
    year={2025},
    organization={Springer}
}

@incollection{menear2023mastering,
    title={Mastering hpc runtime prediction: From observing patterns to a methodological approach},
    author={Menear, Kevin and Nag, Ambarish and Perr-Sauer, Jordan and Lunacek, Monte and Potter, Kristi and Duplyakin, Dmitry},
    booktitle={Practice and Experience in Advanced Research Computing 2023: Computing for the Common Good},
    pages={75--85},
    year={2023}
}

@inproceedings{chiang2002impact,
    title={The impact of more accurate requested runtimes on production job scheduling performance},
    author={Chiang, Su-Hui and Arpaci-Dusseau, Andrea and Vernon, Mary K},
    booktitle={Workshop on Job Scheduling Strategies for Parallel Processing},
    pages={103--127},
    year={2002},
    organization={Springer}
}

@inproceedings{galleguillos2017data,
    title={Data-driven job dispatching in HPC systems},
    author={Galleguillos, Cristian and S{\^\i}rbu, Alina and Kiziltan, Zeynep and Babaoglu, Ozalp and Borghesi, Andrea and Bridi, Thomas},
    booktitle={International Workshop on Machine Learning, Optimization, and Big Data},
    pages={449--461},
    year={2017},
    organization={Springer}
}

@article{savin2021influence,
    title={Influence of job runtime prediction on scheduling quality},
    author={Savin, GI and Lyakhovets, DS and Baranov, AV},
    journal={Lobachevskii Journal of Mathematics},
    volume={42},
    number={11},
    pages={2562--2570},
    year={2021},
    publisher={Springer}
}

@incollection{tanash2019improving,
    title={Improving HPC system performance by predicting job resources via supervised machine learning},
    author={Tanash, Mohammed and Dunn, Brandon and Andresen, Daniel and Hsu, William and Yang, Huichen and Okanlawon, Adedolapo},
    booktitle={Practice and Experience in Advanced Research Computing 2019: Rise of the Machines (Learning)},
    pages={1--8},
    year={2019}
}

@inproceedings{loreti2025duration,
    title={Duration-Informed Workload Scheduler},
    author={Loreti, Daniela and Leone, Davide and Borghesi, Andrea},
    booktitle={International Conference on High Performance Computing},
    pages={3--14},
    year={2025},
    organization={Springer}
}

@inproceedings{borghesi2015power,
    title={Power capping in high performance computing systems},
    author={Borghesi, Andrea and Collina, Francesca and Lombardi, Michele and Milano, Michela and Benini, Luca},
    booktitle={International Conference on Principles and Practice of Constraint Programming},
    pages={524--540},
    year={2015},
    organization={Springer}
}

@article{chen2023pc,
    title={Job runtime prediction of HPC cluster based on PC-Transformer: F. Chen},
    author={Chen, Fengxian},
    journal={The Journal of Supercomputing},
    volume={79},
    number={17},
    pages={20208--20234},
    year={2023},
    publisher={Springer}
}

@book{breiman1984classification,
    title={Classification and Regression Trees},
    author={Breiman, Leo and Friedman, Jerome and Olshen, Richard and Stone, Charles},
    year={1984},
    publisher={Wadsworth}
}

@article{hoerl1970ridge,
    title={Ridge Regression: Biased Estimation for Nonorthogonal Problems},
    author={Hoerl, Arthur E and Kennard, Robert W},
    journal={Technometrics},
    year={1970}
}

@book{hastie2009elements,
    author    = {Trevor Hastie and Robert Tibshirani and Jerome Friedman},
    title     = {The Elements of Statistical Learning: Data Mining, Inference, and Prediction},
    publisher = {Springer Science \& Business Media},
    address   = {New York, NY},
    edition   = {2nd},
    series    = {Springer Series in Statistics},
    year      = {2009},
    isbn      = {978-0-387-84857-0},
    doi       = {10.1007/978-0-387-84858-7}
}

@article{mandi2024decision,
    title={Decision-focused learning: Foundations, state of the art, benchmark and future opportunities},
    author={Mandi, Jayanta and Kotary, James and Berden, Senne and Mulamba, Maxime and Bucarey, Victor and Guns, Tias and Fioretto, Ferdinando},
    journal={Journal of Artificial Intelligence Research},
    volume={80},
    pages={1623--1701},
    year={2024}
}

@InProceedings{yoo2003slurm,
    author="Yoo, Andy B.
    and Jette, Morris A.
    and Grondona, Mark",
    editor="Feitelson, Dror
    and Rudolph, Larry
    and Schwiegelshohn, Uwe",
    title="SLURM: Simple Linux Utility for Resource Management",
    booktitle="Job Scheduling Strategies for Parallel Processing",
    year="2003",
    publisher="Springer Berlin Heidelberg",
    address="Berlin, Heidelberg",
    pages="44--60",
    isbn="978-3-540-39727-4"
}

@inCollection{nitzberg2004pbspro,
    author="Nitzberg, Bill
    and Schopf, Jennifer M.
    and Jones, James Patton",
    editor="Nabrzyski, Jarek
    and Schopf, Jennifer M.
    and W{\k{e}}glarz, Jan",
    title="PBS Pro: Grid Computing and Scheduling Attributes",
    bookTitle="Grid Resource Management: State of the Art and Future Trends",
    year="2004",
    publisher="Springer US",
    address="Boston, MA",
    pages="183--190",
    isbn="978-1-4615-0509-9",
    doi="10.1007/978-1-4615-0509-9_13"
}

@InProceedings{ahn2014flux,
    author={Ahn, Dong H. and Garlick, Jim and Grondona, Mark and Lipari, Don and Springmeyer, Becky and Schulz, Martin},
    booktitle={2014 43rd International Conference on Parallel Processing Workshops}, 
    title={Flux: A Next-Generation Resource Management Framework for Large HPC Centers}, 
    year={2014},
    volume={},
    number={},
    pages={9-17},
    doi={10.1109/ICPPW.2014.15}}

@misc{nussbaum2025,
    title={Nomic Embed: Training a Reproducible Long Context Text Embedder}, 
    author={Zach Nussbaum and John X. Morris and Brandon Duderstadt and Andriy Mulyar},
     year={2025},
    eprint={2402.01613},
    archivePrefix={arXiv},
    primaryClass={cs.CL}
}

@article{wilcoxon1945individual,
    author    = {Frank Wilcoxon},
    title     = {Individual Comparisons by Ranking Methods},
    journal   = {Biometrics Bulletin},
    year      = {1945},
    volume    = {1},
    number    = {6},
    pages     = {80--83}
}

@article{yildirim2026predicting,
    title = {Predicting runtime and resource utilization of jobs on integrated cloud and HPC systems},
    journal = {Future Generation Computer Systems},
    volume = {176},
    pages = {108230},
    year = {2026},
    issn = {0167-739X},
    doi = {https://doi.org/10.1016/j.future.2025.108230},
    author = {Esma Yildirim and Mohab Hussein and Mikhail Titov and Ozgur Ozan Kilic}
}

@article{pumma2017runtime,
    title = {A runtime estimation framework for ALICE},
    journal = {Future Generation Computer Systems},
    volume = {72},
    pages = {65-77},
    year = {2017},
    issn = {0167-739X},
    doi = {https://doi.org/10.1016/j.future.2017.02.040},
    author = {Sarunya Pumma and Wu-chun Feng and Phond Phunchongharn and Sylvain Chapeland and Tiranee Achalakul}
}

@article{bader2024lotaru,
    title = {Lotaru: Locally predicting workflow task runtimes for resource management on heterogeneous infrastructures},
    journal = {Future Generation Computer Systems},
    volume = {150},
    pages = {171-185},
    year = {2024},
    issn = {0167-739X},
    doi = {https://doi.org/10.1016/j.future.2023.08.022},
    author = {Jonathan Bader and Fabian Lehmann and Lauritz Thamsen and Ulf Leser and Odej Kao}
}

@article{cunha2023smdp,
    title = {An SMDP approach for Reinforcement Learning in HPC cluster schedulers},
    journal = {Future Generation Computer Systems},
    volume = {139},
    pages = {239-252},
    year = {2023},
    issn = {0167-739X},
    doi = {https://doi.org/10.1016/j.future.2022.09.025},
    author = {Renato Luiz {de Freitas Cunha} and Luiz Chaimowicz}
}

@article{madon2024replay,
    title = {Replay with Feedback: How does the performance of HPC system impact user submission behavior?},
    journal = {Future Generation Computer Systems},
    volume = {155},
    pages = {66-79},
    year = {2024},
    issn = {0167-739X},
    doi = {https://doi.org/10.1016/j.future.2024.01.024},
    author = {Maël Madon and Georges {Da Costa} and Jean-Marc Pierson}
}

@article{shin2026prediction,
    title = {Prediction-based GPU sharing for distributed training},
    journal = {Future Generation Computer Systems},
    volume = {181},
    pages = {108413},
    year = {2026},
    issn = {0167-739X},
    doi = {https://doi.org/10.1016/j.future.2026.108413},
    author = {Changyong Shin and Younghun Go and Yeonho Yoo and Jinwoo Jeong and Jaehyun Hwang and Gyeongsik Yang and Chuck Yoo}
}

@article{lawenda2025prediction,
    title = {Prediction model of performance–energy trade-off for CFD codes on AMD-based cluster},
    journal = {Future Generation Computer Systems},
    volume = {169},
    pages = {107810},
    year = {2025},
    issn = {0167-739X},
    doi = {https://doi.org/10.1016/j.future.2025.107810},
    author = {Marcin Lawenda and Łukasz Szustak and László Környei}
}




\end{document}